\documentclass{article}

\usepackage{geometry}
\usepackage{amsmath}
\usepackage{siunitx}
\DeclareSIUnit{\atom}{atom}
\usepackage{mhchem}
\usepackage{bm}
\usepackage{subfigure}
\usepackage[numbers,sort&compress]{natbib}
\usepackage{graphicx}
\graphicspath{ {./figures/} }

\usepackage[symbols,nogroupskip,sort=none]{glossaries-extra}

\newlength{\narrowfigurewidth}
\makeatletter
\if@twocolumn
	\AtBeginDocument{\setlength{\narrowfigurewidth}{\columnwidth}}
\else
	\AtBeginDocument{\setlength{\narrowfigurewidth}{0.5\textwidth}}
\fi
\makeatother

\newcommand{\code}[1]{\normalfont\texttt{#1}}
\newcommand{\dd}{\ensuremath{\mathrm{d}}}

\providecommand{\keywords}[1]{%
  \small\textbf{\textit{Keywords:}} #1
}

\glsxtrnewsymbol[description={mole fraction of component \(A\), overall or in a phase (e.g.\ \(x_{\mathrm{Ni}}\))}]{x}{\ensuremath{x_A}}
\glsxtrnewsymbol[description={model parameter \(j\), and the vector of the model parameters}]{theta}{\ensuremath{\theta_j, \boldsymbol{\theta}}}
\glsxtrnewsymbol[description={number of model parameters}]{n_theta}{\ensuremath{n_\theta}}
\glsxtrnewsymbol[description={normalized residual of datum \(i\), \(w_i X_i / \sigma_i\), and the vector of normalized residuals}]{r}{\ensuremath{r_i, \mathbf{r}}}
\glsxtrnewsymbol[description={number of residuals}]{n}{\ensuremath{n}}
\glsxtrnewsymbol[description={likelihood}]{Likelihood}{\ensuremath{\mathcal{L}}}
\glsxtrnewsymbol[description={Jacobian of the normalized residuals with respect to the model parameters, and an element of it}]{J}{\ensuremath{\mathbf{J}, J_{ij}}}
\glsxtrnewsymbol[description={value of parameter \(j\) from parameter generation}]{theta_gen}{\ensuremath{\theta^{\mathrm{gen}}_j}}
\glsxtrnewsymbol[description={standard deviation of the normal prior of parameter \(j\)}]{sigma_p}{\ensuremath{\sigma^{\mathrm{p}}_j}}
\glsxtrnewsymbol[description={step of the model parameters in a Gauss-Newton iteration, or the difference between two sets of parameters}]{Delta_theta}{\ensuremath{\Delta \boldsymbol{\theta}}}
\glsxtrnewsymbol[description={posterior covariance matrix of the model parameters in the Laplace approximation, and the variance of parameter \(m\)}]{Sigma}{\ensuremath{\boldsymbol{\Sigma}, \Sigma_{mm}}}
\glsxtrnewsymbol[description={standard deviation of a measurement or of a predicted quantity (\(3\sigma\) bands span three standard deviations on each side)}]{sigma}{\ensuremath{\sigma}}

\begin{document}

\title{Calphad model optimization, uncertainty quantification, and experimental design from analytical Jansson derivatives}

\author{
  Brandon Bocklund \\
  Materials Science Division, Lawrence Livermore National Laboratory \\
  \texttt{bocklund1@llnl.gov}
}

\maketitle

\begin{abstract}
Uncertainty quantification (UQ) and propagation (UP) of Calphad model parameters have been of interest to both model developers and practitioners, but existing tools have quantified and propagated uncertainty by expensive sampling approaches or through surrogate models that lose the physical constraints and generality of a Gibbs energy minimizer.
In this work, the parameter residual Jacobian is computed from analytical Jansson derivatives of equilibria found by global minimization, with one factorization of the equilibrium matrix per equilibrium for all the parameters.
Computing the Jacobian requires the same work as computing the gradient of the likelihood, and the single factorization makes each evaluation faster than with a recently proposed gradient-based method that factorizes the equilibrium matrix once for each parameter.
Nonlinear least squares with the Jacobian fits the parameters in orders of magnitude fewer evaluations than derivative-free optimizers.
The Laplace approximation is used on the parameter residual Jacobian to give an analytical Gaussian estimate of the posterior distribution without the use of any sampling or surrogate models.
For Cu-Mg-Ni, the Laplace approximation and the uncertainty propagated from it agree with those from ensemble Markov Chain Monte Carlo sampling in the mode of the fit, and the sampling required five orders of magnitude more evaluations of the likelihood.
The same Jacobian also gives the sensitivities of the data to the parameters, the propagated uncertainty of phase diagrams and properties, and the expected information gain of new experiments.
Examples of model parameter optimization, sensitivity analysis, UQ, UP, and the use of uncertainty information in the design of experiments are given for the Cu-Mg-Ni ternary system.
This approach is implemented in the open-source PyCalphad and ESPEI software packages.
\end{abstract}


\section{Introduction}

Algorithms for the forward problem of the Calphad method, calculating the phase equilibria for a given set of model parameters, \(\boldsymbol{\theta}\), are well established, fast, and accurate, and are implemented in commercial software such as Thermo-Calc \cite{andersson2002}, FactSage \cite{bale2016Calphad}, Pandat \cite{cao2009}, MatCalc \cite{kozeschnik2000}, and MTDATA \cite{davies2002Calphad} and in open-source software such as OpenCalphad \cite{sundman2015}, Thermochimica \cite{piro2013}, and PyCalphad \cite{otis2017PycalphadCALPHADbasedComputational}.
The inverse problem, the Calphad assessment, is to find the parameters that best describe the available thermochemical and phase equilibrium data, and it remains the time-intensive part of the Calphad method \cite{lukas2007ComputationalThermodynamicsCalphad}.

Lukas \emph{et al.}~\cite{lukas1977} posed the inverse problem as a least squares problem that uses different types of data simultaneously.
Lukas \emph{et al.}\ solved the problem by Gauss's method with analytical derivatives, which they obtained by writing each residual as an explicit function of the parameters at the measured temperature and compositions, so that the phase diagram data required no equilibrium calculations.
PARROT in Thermo-Calc \cite{jansson1984parrot} minimizes a weighted sum of squares derived from maximum likelihood, with derivatives from finite differences because the residuals of equilibrium data are implicit functions of the parameters.
K\"onigsberger \cite{konigsberger1991} added a prior on the parameters to the least squares problem in a sequential Bayes algorithm, and the optimizer of ChemSage later added such a prior \cite{konigsberger1995}.
PanOptimizer in Pandat \cite{cao2009} and the Calphad Optimizer of FactSage \cite{reis2025Calphad} also minimize weighted sums of squares, the latter with derivative-free optimizers.
From the same finite difference derivatives, Jansson \cite{jansson1984parrot} estimated the covariance of the parameters and proposed to choose new experiments by the decrease of the volume of the confidence region of the parameters.
K\"onigsberger \cite{konigsberger1991} instead chose the position of the next measurement by the variance of the measured quantity that the linearized covariance of the parameters predicts, and Malakhov \cite{malakhov1997} propagated the covariance of the parameters from least squares to confidence intervals of calculated phase boundaries and invariants.

Stan and Reardon \cite{stan2003BayesianApproachEvaluating} combined Bayesian statistics with a genetic algorithm to evaluate the uncertainty of thermodynamic data and phase diagrams, and Honarmandi \emph{et al.}~\cite{honarmandi2019uq-calphad} reviewed the methods of uncertainty quantification (UQ) and uncertainty propagation (UP) that have since been applied to Calphad models.
ESPEI \cite{bocklund2019} and other Bayesian assessments \cite{duong2016Calphad,otis2017uq,honarmandi2019,paulson2019} sample the posterior distribution of the parameters with Markov Chain Monte Carlo (MCMC) methods, such as the ensemble sampler of emcee \cite{goodman2010,foreman-mackey2013}.
The samples give both the optimal parameters and the uncertainty of the parameters.
However, MCMC requires many evaluations of the likelihood with each likelihood evaluation requiring many equilibrium calculations.
For example, ensemble MCMC used 45,000 evaluations of the likelihood to sample the parameters of Cu-Mg \cite{paulson2019} and 122,824 evaluations to sample the parameters of Cr-Fe \cite{kunselman2026ActaMaterialia}.

Optimization methods that use derivatives of the objective function require far fewer evaluations than derivative-free methods \cite{audet2026,kunselman2025ActaMaterialia}.
For Calphad models, the derivatives of the compositions of the phases and the other results of an equilibrium calculation with respect to the parameters require differentiating through the minimization of the Gibbs energy.
Sundman \emph{et al.}~\cite{sundman2015} described how the derivatives of equilibrium results with respect to the conditions follow from one linear solve with the equilibrium matrix of the converged equilibrium, a method that Bo Jansson implemented in Thermo-Calc in the 1980s and that Larsson and Jansson \cite{larsson2015Calphada} later published in general form.
Thermo-Calc calls these derivatives dot derivatives \cite{sundman2015}, and Kunselman \emph{et al.}~\cite{kunselman2024} call these derivatives Jansson derivatives.
Otis \emph{et al.}~\cite{otis2020} and Ury \emph{et al.}~\cite{ury2022} treated the model parameters as potentials to compute the sensitivities of the likelihood and of equilibrium results to the parameters.
Automatic differentiation of the Gibbs energy models has also been used to fit Calphad model parameters to thermochemical and phase equilibrium data by gradient-based optimization \cite{guan2022ScriptaMaterialia,zhang2026}.
Zhang \emph{et al.}~\cite{zhang2025Calphad} fit the parameters of binary systems by the gradient method of Barzilai and Borwein with residuals of the common tangent condition at the measured compositions of the phases, which, like the residuals of Lukas \emph{et al.}~\cite{lukas1977}, require no equilibrium calculations.
Where a measurement gives the composition of only one phase, Zhang \emph{et al.}\ added the unknown composition of the other phase to the variables of the optimization.
Kunselman \emph{et al.}\ then used Jansson derivatives to compute analytical gradients of the likelihood of ESPEI \cite{kunselman2025ActaMaterialia} and to sample the posterior with Hamiltonian Monte Carlo \cite{kunselman2026ActaMaterialia}.
With these gradients, a nonlinear conjugate gradient method found a higher likelihood for Cu-Mg in 110 evaluations than ensemble MCMC found in 42,240 \cite{kunselman2025ActaMaterialia}.
However, this implementation constructs and factorizes the equilibrium matrix once for each parameter at each equilibrium, so the time of each evaluation of the gradient grows with the number of parameters.
The optimizer also stopped early due to line search failures unless the parameters were rescaled \cite{kunselman2025ActaMaterialia} because Calphad model parameters span several orders of magnitude and are highly correlated \cite{bocklund2019,otis2020}, and the need to rescale the parameters limits the general applicability of the method.

Calphad assessments also benefit from fast feedback between fitting the parameters and evaluating the data.
In the workflows of PARROT, an assessor typically optimizes a small number of parameters at a time and adjusts the weights and the selection of the data between repeated optimizations \cite{tang2016UsingPARROTModule}.
Tools that can quickly quantify how well the data determine the parameters, propagate uncertainty to properties and phase diagrams, and identify which new experiment would maximally reduce the uncertainty would extend this feedback beyond the residuals of the fit.

In this work, the Jacobian of the residuals of all the data with respect to all the parameters is computed from analytical Jansson derivatives with one factorization of the equilibrium matrix per equilibrium.
Computing this Jacobian is shown to require the same work as computing the gradient of the likelihood, and less work than the gradients of Kunselman \emph{et al.}~\cite{kunselman2025ActaMaterialia}, which factorize the equilibrium matrix once for each parameter.
The analytical Jacobian allows the covariance of the parameters and the criteria for choosing new experiments to be computed directly instead of the finite difference approach of Jansson \cite{jansson1984parrot}.
With the Jacobian, the parameters are fit by a Gauss-Newton method, as in the method of Lukas \emph{et al.}~\cite{lukas1977}, but with the derivatives taken through equilibria found by global minimization at the current parameters, so that the parameters can be fit to data of any property that PyCalphad can compute.
This approach enables assessments with feedback loops on timescales of seconds to minutes on consumer hardware without parallelization, which supports rapid iteration on the data and the models and allows new assessment workflows \cite{kushwaha2026,arroyave2026a}.
The same Jacobian gives the uncertainty of the parameters, the propagated uncertainty of phase diagrams and properties, and the expected information gain of new experiments at little more than the cost of the fit.
The following sections describe the theory of these methods, benchmark the performance on the Cu-Mg and Cu-Mg-Ni systems, and demonstrate how the Jacobian can be used for UQ, UP, and the design of experiments.

\section{Theory}\label{section:theory}

\subsection{Jansson derivatives with respect to the model parameters}

Following Sundman \emph{et al.}~\cite{sundman2015} and Kunselman \emph{et al.}~\cite{kunselman2024}, and neglecting other internal constraints such as charge balance, the Lagrangian of a system at equilibrium is
\begin{equation} \label{eq:lagrangian-system}
	\begin{split}
		L = {} & \sum_\alpha \aleph^\alpha G_M^\alpha + \sum_A \mu_A \left( N_A - \sum_\alpha \aleph^\alpha M^\alpha_A \right)
		+ \sum_\alpha \sum_s \eta^\alpha_s \left(1 - \sum_i y^\alpha_{is}\right)
	\end{split}
\end{equation}
where \(\aleph^\alpha\) is the amount of phase \(\alpha\) in moles of formula units, \(G_M^\alpha\) is the Gibbs energy of \(\alpha\) per mole of formula units, \(\mu_A\) is the chemical potential of component \(A\), and \(N_A\) is the amount of \(A\) in the system.
\(M^\alpha_A\) is the amount of \(A\) per formula unit of \(\alpha\), \(y^\alpha_{is}\) is the site fraction of constituent \(i\) on sublattice \(s\) of \(\alpha\), and \(\eta^\alpha_s\) is the Lagrange multiplier of the constraint that the site fractions on sublattice \(s\) sum to one.
The stationary point of Equation~\ref{eq:lagrangian-system} is solved following Hillert's two-step method \cite{hillert1981,sundman2015} by alternating steps of solving
\begin{equation} \label{eq:lagrangian-phase}
	\frac{\partial L}{\partial \aleph^\alpha} = G^\alpha_M - \sum_A \mu_A M^\alpha_A = 0
\end{equation}
for the chemical potentials and the amounts of the stable phases, and
\begin{equation} \label{eq:lagrangian-site-fraction}
	\frac{\partial L}{\partial y^\alpha_{is}} = \aleph^\alpha \frac{\partial G^\alpha_M}{\partial y^\alpha_{is}} - \aleph^\alpha \sum_A \mu_A \frac{\partial M^\alpha_A}{\partial y^\alpha_{is}} - \eta^\alpha_s = 0
\end{equation}
for the site fractions of each phase.

At a converged equilibrium, these equations continue to hold when a condition \(k_j\), such as the temperature or a system mole fraction, changes by a small amount.
Differentiating the equations therefore gives a linear system for the response of the equilibrium to \(k_j\).
Jansson \cite{jansson1984} eliminated the changes of the site fractions phase by phase with the inverse of the phase matrix, which leaves the system-dependent variables, \(\mathbf{W}\), as the unknowns.
These variables are the chemical potentials, the amounts of the stable phases, and any potential that is not a condition of the equilibrium \cite{kunselman2024}.
Sundman \emph{et al.}~\cite{sundman2015} showed that the derivatives of the results of an equilibrium with respect to a condition then follow from
\begin{equation} \label{eq:jansson-derivative}
	\mathbf{E} \frac{\dd \mathbf{W}}{\dd k_j} = \mathbf{b}_j
\end{equation}
where \(\mathbf{E}\) is the equilibrium matrix, assembled from the inverted phase matrices at the converged equilibrium, and \(\mathbf{b}_j\) is the negative of the partial derivative of the equations of the equilibrium with respect to \(k_j\).
The derivative of any other result of the equilibrium, \(z\), such as the composition of a phase, follows from the chain rule over \(\mathbf{W}\) and the site fractions.
The total derivative \(\dd z / \dd k_j\) is called the Jansson derivative by Kunselman \emph{et al.}~\cite{kunselman2024} and ``the rate of change at equilibrium'' by Larsson and Jansson \cite{larsson2015Calphada}, who considered only the temperature, the pressure, and the amounts of the components as conditions.

The model parameters enter Equations~\ref{eq:lagrangian-phase} and \ref{eq:lagrangian-site-fraction} only through \(G^\alpha_M\), in the same way as the temperature, so each parameter can be treated as a condition \cite{otis2020,ury2022,kunselman2025ActaMaterialia}, and Equation~\ref{eq:jansson-derivative} with \(k_j = \theta_j\) gives \(\dd z / \dd \theta_j\) for any result.
Since the Jansson derivative requires one linear solve at the converged equilibrium, computing the Jansson derivative is much faster than the additional equilibrium calculations per parameter that finite differences require.
The implementation of Kunselman \emph{et al.}~\cite{kunselman2025ActaMaterialia} uses the bordered form of Equation~\ref{eq:jansson-derivative} of Sundman \emph{et al.}~\cite{sundman2015}, where the condition is added to the unknowns along with a row that fixes the change of the condition to one.
This implementation constructs and factorizes the bordered equilibrium matrix, including the inversions of the phase matrices, once for each parameter.
However, only the right-hand side of Equation~\ref{eq:jansson-derivative} depends on \(\theta_j\), while \(\mathbf{E}\) and the inverted phase matrices depend only on the converged equilibrium, as in the formulation of Larsson and Jansson \cite{larsson2015Calphada}, where the matrix is the Hessian of the Lagrangian.
Malakhov \cite{malakhov1997} also noted that the derivatives of a phase boundary with respect to each coefficient and the Newton iterations of the phase equilibrium share one matrix.
Factorizing a dense \(n_W \times n_W\) matrix, for example by LU decomposition, takes \(\mathcal{O}(n_W^3)\) operations, solving for each right-hand side by forward and backward substitution takes \(\mathcal{O}(n_W^2)\) operations \cite{golub2013}, and linear algebra libraries such as LAPACK \cite{anderson1999} solve for many right-hand sides with one factorization.
Writing Equation~\ref{eq:jansson-derivative} for all \(n_\theta\) parameters at once gives
\begin{equation} \label{eq:jansson-derivative-all}
	\mathbf{E} \frac{\dd \mathbf{W}}{\dd \boldsymbol{\theta}} = \mathbf{B}
\end{equation}
where column \(j\) of \(\mathbf{B}\) is \(\mathbf{b}_j\).
In the bordered form, the border holds the \(n_\theta\) columns of \(\mathbf{B}\) and an \(n_\theta \times n_\theta\) identity matrix, so that the bordered system also has \(n_\theta\) right-hand sides.
In this work, the equilibrium matrix is therefore constructed and factorized once for each equilibrium instead of once for each parameter, and the derivatives with respect to all the parameters are computed with the single factorization.
Since \(n_W\) is small, equal to \(c + p\) for \(c\) components and \(p\) stable phases at fixed temperature and pressure, with \(p \leq c\) by the Gibbs phase rule, most of the time saved comes from constructing \(\mathbf{E}\) once rather than from the arithmetic of the factorization.

\subsection{Likelihood and residual Jacobian}

ESPEI assumes that the residual, \(X_i\), between the model and datum \(i\) is normally distributed with a standard deviation of \(\sigma_i / w_i\), where \(\sigma_i\) is a default for each type of data and \(w_i\) is the weight of the datum \cite{bocklund2019}.
This likelihood is the probabilistic form of the weighted sum of squares that other Calphad optimizers minimize \cite{lukas1977,jansson1984parrot,konigsberger1995,reis2025Calphad}.
With the normalized residuals \(r_i = w_i X_i / \sigma_i\), the log-likelihood of \(n\) residuals is
\begin{equation} \label{eq:log-likelihood}
	\ln \gls{Likelihood}(\boldsymbol{\theta}) = -\frac{1}{2} \sum_{i=1}^n r_i^2.
\end{equation}
For a phase equilibrium datum, \(X_i\) is the driving force of a phase at the measured composition to a target hyperplane, which is the average of the tangent hyperplanes of the phases in equilibrium, each at the measured composition of the phase (\(\sigma_i = \SI{1000}{\joule\per\mole}\) by default).
In this work, the tangent hyperplane of each phase is from a single-phase local equilibrium of the phase at its measured composition, rather than a global equilibrium at the measured composition as done in earlier versions of ESPEI \cite{bocklund2019}.
The set of stable phases of a global equilibrium changes where the measured composition crosses a calculated phase boundary, so the residuals of the global equilibria are not smooth at the parameters of near optimal fits, and gradient-based optimizers can stop there before the optimum.
For thermochemical data and activities, \(X_i\) is the difference between the calculated and measured property or chemical potential, with \(\sigma_i = \SI{500}{\joule\per\mole}\) for enthalpies and activities \cite{bocklund2019,kunselman2025ActaMaterialia}.
Kunselman \emph{et al.}~\cite{kunselman2025ActaMaterialia} derived \(\dd X_i / \dd \theta_j\) for each type of residual in ESPEI from Jansson derivatives, and the same approach applies to a residual of any equilibrium property that PyCalphad can compute.

The derivatives of all the residuals with respect to all the parameters form the \(n \times n_\theta\) Jacobian of the residuals,
\begin{equation} \label{eq:jacobian}
	J_{ij} = \frac{\partial r_i}{\partial \theta_j} = \frac{w_i}{\sigma_i} \frac{\dd X_i}{\dd \theta_j}
\end{equation}
and the gradient of the log-likelihood is
\begin{equation} \label{eq:likelihood-gradient}
	\nabla_{\boldsymbol{\theta}} \ln \gls{Likelihood} = -\mathbf{J}^{\mathsf{T}} \mathbf{r}
\end{equation}
where \(\mathbf{r}\) is the vector of normalized residuals.
Computing the gradient therefore requires every element of \(\mathbf{J}\).
The gradient-based optimization of Kunselman \emph{et al.}~\cite{kunselman2025ActaMaterialia} computed every element of \(\mathbf{J}\) at every evaluation and kept only the product \(\mathbf{J}^{\mathsf{T}} \mathbf{r}\).
Keeping \(\mathbf{J}\) requires no additional equilibrium calculations or linear solves, and the rest of this work uses \(\mathbf{J}\) for optimization, uncertainty quantification, and the design of experiments.
With a normal prior, \(p(\boldsymbol{\theta})\), on each parameter, centered on the value from parameter generation, \(\theta^{\mathrm{gen}}_j\), with standard deviation \(\sigma^{\mathrm{p}}_j\), the maximum a posteriori (MAP) problem adds one normalized residual, \((\theta_j - \theta^{\mathrm{gen}}_j)/\sigma^{\mathrm{p}}_j\), for each parameter.
The MAP problem is therefore also a sum of squared residuals.

\subsection{Optimization}

Derivative-free optimizers, such as Powell's method \cite{powell1964TheComputerJournal} and the mesh adaptive direct search of NOMAD \cite{audet2022ACMTrans.Math.Softw.}, use only evaluations of the likelihood.
Quasi-Newton methods, such as L-BFGS-B \cite{byrd1995SIAMJ.Sci.Comput.}, build an approximation of the Hessian from the gradients at successive iterations, and Kunselman \emph{et al.}~\cite{kunselman2025ActaMaterialia} used the nonlinear conjugate gradient method of SciPy, which also uses only the gradient.
When the objective is a sum of squared residuals, as in Equation~\ref{eq:log-likelihood}, the Jacobian gives the Gauss-Newton approximation of the Hessian, \(\mathbf{J}^{\mathsf{T}} \mathbf{J}\), which neglects the second derivatives of the residuals and is accurate when the residuals are small or nearly linear in the parameters \cite{nocedal2006}.
Each Gauss-Newton iteration then solves
\begin{equation} \label{eq:gauss-newton}
	\mathbf{J}^{\mathsf{T}} \mathbf{J} \, \Delta \boldsymbol{\theta} = -\mathbf{J}^{\mathsf{T}} \mathbf{r}
\end{equation}
for the step \(\Delta \boldsymbol{\theta}\).
A trust region method takes the step of Equation~\ref{eq:gauss-newton} when that step lies inside the trust region and a Levenberg-Marquardt step otherwise \cite{nocedal2006}.
The steps of first-order methods, such as L-BFGS-B and nonlinear conjugate gradients, depend on the units of the parameters, while the columns of \(\mathbf{J}\) give the scale of each parameter, so a trust region scaled by the norms of the columns of \(\mathbf{J}\) does not require scaling the parameters \cite{nocedal2006}.
Least squares and the gradient-based optimizers are local methods, which converge to an optimum near the starting parameters.
Strategies for global optimization of the parameters are out of scope for this work.

\subsection{Uncertainty quantification}

UQ with MCMC has two costs, sampling the posterior and propagating the samples, sometimes thousands of samples, through an equilibrium calculation for every prediction \cite{paulson2019}.
Ury \emph{et al.}~\cite{ury2022} eliminated the cost of UP by propagating the covariance matrix of the MCMC samples analytically instead of through posterior samples, and Kunselman \emph{et al.}~\cite{kunselman2026ActaMaterialia} did the same with Hamiltonian Monte Carlo.
However, the cost of UQ by sampling remains and increases with the number of parameters due to the curse of dimensionality \cite{huijser2015}.

The Jacobian instead gives the covariance required by the method of Ury \emph{et al.}~\cite{ury2022} without the expensive sampling step.
PARROT already estimated the covariance of the parameters from finite difference derivatives of the residuals \cite{jansson1984parrot}, and Kunselman \emph{et al.}~\cite{kunselman2024} noted that analytical derivatives with respect to the parameters could provide the information matrices of maximum likelihood analyses.
In the Laplace approximation \cite{tierney1986JournaloftheAmericanStatisticalAssociation}, the logarithm of the posterior is expanded to second order about the MAP parameters, \(\hat{\boldsymbol{\theta}}\), which gives
\begin{equation} \label{eq:laplace}
	p(\boldsymbol{\theta} | D) \approx \mathcal{N}\left(\hat{\boldsymbol{\theta}}, \boldsymbol{\Sigma}\right), \quad \boldsymbol{\Sigma} = \left(\mathbf{J}^{\mathsf{T}} \mathbf{J} + \boldsymbol{\Sigma}_{\mathrm{p}}^{-1}\right)^{-1}
\end{equation}
where \(D\) is the data, \(\mathcal{N}\) is a multivariate normal distribution, \(\boldsymbol{\Sigma}\) is the posterior covariance matrix, \(\mathbf{J}\) is the Jacobian of the normalized residuals of the data at \(\hat{\boldsymbol{\theta}}\), and \(\boldsymbol{\Sigma}_{\mathrm{p}} = \mathrm{diag}((\sigma^{\mathrm{p}}_j)^2)\) is the covariance matrix of the prior.
The precision matrix, \(\boldsymbol{\Sigma}^{-1}\), is the Gauss-Newton approximation of the Hessian of the negative log-posterior, which neglects the second derivatives of the residuals of the data, and the prior adds \(\boldsymbol{\Sigma}_{\mathrm{p}}^{-1}\) exactly, since the residuals of a normal prior are linear in the parameters.
For data that are linear in the parameters, Equation~\ref{eq:laplace} is exact, and Gu\'eneau \emph{et al.}~\cite{gueneau2022Thermo} used this closed-form posterior in an assessment of U-Te, but propagated the posterior to the phase diagram by Monte Carlo sampling, since the phase boundaries are not linear in the parameters.
Without the prior, \(\mathbf{J}^{\mathsf{T}} \mathbf{J}\) is the Fisher information of the data, and the inverse of the Fisher information is the Cram\'er-Rao bound, which Otis \emph{et al.}~\cite{otis2020} compared with MCMC posteriors of Cr-Ni.
Arr\'{o}yave \cite{arroyave2026a} approximated the posterior of Cr-Ni as a mixture of Laplace approximations at several optima, with the Hessian of the negative log-posterior at each optimum from central differences of the analytical gradients of Kunselman \emph{et al.}~\cite{kunselman2025ActaMaterialia}, and propagated the mixture to the phase diagram by sampling.
Since least squares already computes \(\mathbf{J}\) at \(\hat{\boldsymbol{\theta}}\), the Laplace approximation of Equation~\ref{eq:laplace} requires only the inversion of an \(n_\theta \times n_\theta\) matrix, while a Hessian from central differences of the gradient requires \(2 n_\theta\) additional evaluations of the gradient.
Two sets of parameters that differ by \(\Delta \boldsymbol{\theta}\) are a Mahalanobis distance \(\sqrt{\Delta \boldsymbol{\theta}^{\mathsf{T}} \boldsymbol{\Sigma}^{-1} \Delta \boldsymbol{\theta}}\) apart, which is the difference in units of the standard deviations of the parameters, accounting for the correlations between the parameters.
Two fits with a Mahalanobis distance less than unity therefore describe the data equally well within the uncertainty of the parameters.
The Laplace approximation is accurate when the posterior is close to a multivariate normal distribution, as Honarmandi \emph{et al.}~\cite{honarmandi2019} found for MCMC posteriors.

\subsection{Uncertainty propagation}

For a vector of results, \(\mathbf{z}\), that PyCalphad computes, the covariance of \(\mathbf{z}\) is \cite{jansson1984parrot,malakhov1997,ury2022,kunselman2026ActaMaterialia}
\begin{equation} \label{eq:propagation}
	\boldsymbol{\Sigma}_z = \mathbf{J}_z \boldsymbol{\Sigma} \mathbf{J}_z^{\mathsf{T}}
\end{equation}
where \(\mathbf{J}_z = \dd \mathbf{z} / \dd \boldsymbol{\theta}\) follows from Equation~\ref{eq:jansson-derivative-all}.
Equation~\ref{eq:propagation} is exact for results that are linear in the parameters, such as the properties of a phase at a fixed configuration in this work, and it is a first-order approximation for results of an equilibrium.

The posterior covariance describes how well the data determine the parameters, given the standard deviations of the residuals.
The credible bands of Equation~\ref{eq:propagation} therefore describe where the prediction of the model lies, and they are narrower than the scatter of the data, as Ury \emph{et al.}~\cite{ury2022} also observed.
Calibrating the standard deviations, for example by the methods compared by Paulson \emph{et al.}~\cite{paulson2020}, is out of scope for this work.

Malakhov \cite{malakhov1997} and Ury \emph{et al.}~\cite{ury2022} propagated the uncertainty of a binary phase boundary either to the composition at a fixed temperature or to the temperature at a fixed composition.
The first fails where a boundary is horizontal and cannot give the temperature of an invariant, and the second fails where a boundary is vertical.
Here, both approaches are generalized by defining the uncertainty band in the direction normal to each phase boundary.
At each point on the zero phase fraction line of \(\beta\) that bounds the \(\alpha + \beta\) region, the Jansson derivatives of the composition of \(\alpha\) at fixed temperature and of the temperature at fixed composition are computed with \(\beta\) fixed at zero amount.
To first order, both derivatives give the same normal displacement, so at each point the better conditioned derivative is used, with the normal measured in the coordinates of the plot.
This choice follows the algorithms that map phase diagrams, which fix a phase at zero amount along each boundary and step along the axis variable that changes most rapidly \cite{sundman2021Calphad}.
The temperature of a three-phase invariant in a binary system follows from an equilibrium of the three phases with the phase of intermediate composition fixed at zero amount, the overall composition at the composition of that phase, and the temperature free.
This equilibrium also gives an ellipse for each phase at the invariant.
In a ternary isothermal section, the vertices of each tie-triangle follow from a three-phase equilibrium at fixed temperature.
Since the edges of a tie-triangle are straight lines between the vertices, the uncertainty normal to each edge follows from the joint covariance of the two vertices of the edge.
In contrast, Kunselman \emph{et al.}~\cite{kunselman2026ActaMaterialia} propagated the uncertainty to the ends of a tie-line at a fixed overall composition.
The resulting ellipses are stretched along the boundary, because the tie-line moves along the boundary as the parameters change.

\subsection{Sensitivity and design of experiments}

Otis \emph{et al.}~\cite{otis2020} measured how much a set of phase equilibrium data helps reduce the variance of a parameter \(\theta_m\) with a scaled sensitivity.
The scaled sensitivity is the sum of the squared derivatives of the residuals with respect to \(\theta_m\), each weighted by the ratio of the variance of \(\theta_m\) from MCMC to the variance of the residual.
Here, the same quantity is computed for every type of data with the variance from the Laplace approximation, per residual so that datasets of different sizes can be compared,
\begin{equation} \label{eq:scaled-sensitivity}
	Z_{dm} = \frac{\Sigma_{mm}}{n_d} \sum_{i \in d} J_{im}^2
\end{equation}
where \(n_d\) is the number of residuals of dataset \(d\) and \(\Sigma_{mm}\) is the variance of \(\theta_m\).
\(Z_{dm}\) is the mean squared change of the normalized residuals of dataset \(d\) when \(\theta_m\) changes by one standard deviation.

Jansson \cite{jansson1984parrot} proposed to choose the experiment that most decreases the volume of the confidence region of the parameters, and K\"onigsberger \cite{konigsberger1991} chose the position of the next measurement by the predicted variance of the measured quantity.
Here, experiments are chosen by the expected information gain of Lindley \cite{lindley1956Ann.Math.Statist.}, which is the mutual information between the parameters and the outcome of an experiment \cite{chaloner1995Statist.Sci.}.
Let \(\mathbf{J}_e\) be the Jacobian of the normalized residuals of a candidate experiment at the current MAP parameters.
For a linear model, the expected information gain of the experiment is
\begin{equation} \label{eq:expected-information-gain}
	\mathrm{EIG} = \frac{1}{2} \ln \frac{\det \left(\boldsymbol{\Sigma}^{-1} + \mathbf{J}_e^{\mathsf{T}} \mathbf{J}_e\right)}{\det \boldsymbol{\Sigma}^{-1}}
\end{equation}
in units of nats, where \(\boldsymbol{\Sigma}\) is the current posterior covariance.
The expected information gain is the logarithm of the ratio of the volumes of the credible regions of the parameters before and after the experiment, the Bayesian counterpart of the criterion of Jansson \cite{jansson1984parrot}, and Equation~\ref{eq:expected-information-gain} requires no samples and no density estimates.
For one measurement with standard deviation \(\sigma\) of a result \(z\) predicted with standard deviation \(\sigma_z\), the gain is \(\frac{1}{2} \ln (1 + \sigma_z^2 / \sigma^2)\), which is about \(\ln (\sigma_z / \sigma)\) when \(\sigma_z \gg \sigma\) and close to zero when \(\sigma_z \ll \sigma\).
Ranking single measurements with the same \(\sigma\) by the expected information gain therefore gives the same order as ranking by the predicted variance of K\"onigsberger \cite{konigsberger1991}.

To check a design, the information that new data realize is the Kullback-Leibler divergence \cite{kullback1951Ann.Math.Statist.} of the updated Laplace posterior, \(\mathcal{N}(\hat{\boldsymbol{\theta}}_1, \boldsymbol{\Sigma}_1)\), from the current Laplace posterior, \(\mathcal{N}(\hat{\boldsymbol{\theta}}_0, \boldsymbol{\Sigma}_0)\),
\begin{equation} \label{eq:realized-information-gain}
	\begin{split}
		D_{\mathrm{KL}} = \frac{1}{2} \Bigg[ & \mathrm{tr}\left(\boldsymbol{\Sigma}_0^{-1} \boldsymbol{\Sigma}_1\right) - n_\theta + \ln \frac{\det \boldsymbol{\Sigma}_0}{\det \boldsymbol{\Sigma}_1}
		+ \left(\hat{\boldsymbol{\theta}}_1 - \hat{\boldsymbol{\theta}}_0\right)^{\mathsf{T}} \boldsymbol{\Sigma}_0^{-1} \left(\hat{\boldsymbol{\theta}}_1 - \hat{\boldsymbol{\theta}}_0\right) \Bigg]
	\end{split}
\end{equation}
where the last term in the brackets is the squared Mahalanobis distance by which the new data move the MAP parameters.
For a linear model and a correct current posterior, the average of Equation~\ref{eq:realized-information-gain} over the possible outcomes equals Equation~\ref{eq:expected-information-gain}.

\section{Methods}\label{section:methods}

All calculations used ESPEI 0.11, PyCalphad 0.13, and SciPy 1.18.1 \cite{virtanen2020NatMethods} with Python 3.14.10 on a Mac~Studio with an Apple~M5~Max processor and \SI{48}{GB} of memory, without any thread or process parallelization, except for the ensemble MCMC of emcee 2.2.1 \cite{foreman-mackey2013}, which evaluated the walkers in 18 parallel processes.

The Cu-Mg-Ni system, which Gorsse and Shiflet \cite{gorsse2002Calphad} and Xiong \emph{et al.}~\cite{xiong2008Calphad} assessed, is the example for the rest of this work.
As a starting point for each optimization, 38 parameters were generated with ESPEI from the thermochemical data \cite{bocklund2019,bocklund2024}, and the fit includes a weakly informative normal prior on each parameter with \(\sigma^{\mathrm{p}}_j = |\theta^{\mathrm{gen}}_j|\).

To compare the optimizers, two sets of benchmark fits were performed starting from the generated parameters in both cases.
First, the parameters of the Cu-Mg subsystem were fit to the Cu-Mg data and, second, all the parameters were fit to all the data of the Cu-Mg-Ni system.
Least squares used the trust region reflective method of SciPy's \code{least\_squares} \cite{branch1999SIAMJ.Sci.Comput.} with the trust region scaled by the columns of \(\mathbf{J}\) (\code{x\_scale='jac'}), and NOMAD 4.6 ran through PyNomadBBO.
Powell's method, NOMAD, and L-BFGS-B optimized each parameter divided by the magnitude of its generated value, so that every scaled parameter started at \(\pm 1\).
L-BFGS-B was also run with the gradients of Kunselman \emph{et al.}~\cite{kunselman2025ActaMaterialia}, which construct and factorize the bordered equilibrium matrix once for each parameter.
Each method ran until the convergence criterion of that method was met, with no cap on the evaluations, except that NOMAD was stopped after 20,000 evaluations.
The ensemble sampler of emcee ran 8 walkers per parameter for 6000 iterations for Cu-Mg and 8000 iterations for Cu-Mg-Ni.
The walkers were initialized with the default of ESPEI, by sampling from an uncorrelated multivariate normal distribution centered on the generated parameters with a standard deviation of 10\% of the magnitude of each parameter.
Tables~\ref{tab:optimizer-benchmark} and \ref{tab:optimizer-convergence} give the Mahalanobis distance of the best set of parameters found by each method from the least squares optimum, computed with the posterior covariance at the optimum, and for emcee the distance of the sample with the highest log-posterior.

In an equilibrated alloy, the overall composition and the annealing temperature are fixed, and the compositions of the phases are measured, for example by electron probe microanalysis (EPMA) of a quenched sample \cite{zhao2007}.
In differential scanning calorimetry (DSC), the composition of an alloy is fixed, and the temperatures of the thermal arrests are measured \cite{zhao2007}.
The fitted model predicts the outcome of each candidate experiment: the compositions of the phases of the tie-line through an equilibrated alloy, and the temperature of each arrest in DSC, where the alloy crosses a phase boundary of the calculated phase diagram.
The Jacobian of each outcome is the Jansson derivative of the calculated composition or temperature, the same derivative that gives the bands on the phase diagrams, divided by the standard deviation of the measurement.
These standard deviations are 1 at.\% for compositions and \SI{10}{\kelvin} for temperatures, with the uncertainty of the controlled quantity propagated through the slope of the boundary, as in the weights of Lukas \emph{et al.}~\cite{lukas1977}.
The candidate alloys for both types of experiment were on a grid of 0.01 in mole fraction, and the equilibrated alloys on a grid of \SI{10}{\kelvin} in temperature.
To check the expected gain against the realized gain with the residuals of the fit, the datasets describing FCC Cu-Ni (activities, enthalpies and entropies of mixing, and points on the miscibility gap) were all withheld from a fit starting from the generated parameters.
For each withheld dataset, the expected gain was predicted from the fit without the withheld data, and the realized gain was computed with Equation~\ref{eq:realized-information-gain} after that dataset alone was added back to the data of the fit and the parameters were refit.

\section{Results and discussion}\label{section:results}

Table~\ref{tab:optimizer-benchmark} compares the optimizers on Cu-Mg.
Powell's method and NOMAD needed thousands of evaluations of the likelihood.
With the same likelihood, L-BFGS-B needed 229 evaluations with the gradients of Kunselman \emph{et al.}\ and 320 with one factorization per equilibrium, and both ended at the same optimum.
Each evaluation with one factorization per equilibrium was 25 times faster than with the gradients of Kunselman \emph{et al.}, which construct and factorize the equilibrium matrix once for each of the 18 parameters at each equilibrium.
Least squares with the Jacobian converged in 7 evaluations, more than an order of magnitude fewer than L-BFGS-B and three orders of magnitude fewer than NOMAD, and each evaluation took about the same time as an evaluation of the gradient.
All the optimizers ended within a Mahalanobis distance of 0.6 of the least squares optimum, and all except Powell's method within 0.05, so these fits give the same phase diagrams and properties within the uncertainty of the parameters.
Since the walkers of emcee sample the posterior, the mean log-posterior of the walkers approaches \(\ln p(\hat{\boldsymbol{\theta}} | D) - n_\theta / 2\), the average log-posterior of a Gaussian posterior with \(n_\theta\) parameters, instead of the maximum.
The walkers reached this value after about 1000 iterations, or 144,000 evaluations, and the best of all the samples was a Mahalanobis distance of 1.6 from the least squares optimum.

\begin{table*}
	\centering
	\caption{Fits of the parameters of Cu-Mg from the generated parameters. Powell's method, NOMAD, and emcee evaluate the log-posterior only. The gradients of Kunselman \emph{et al.}~\cite{kunselman2025ActaMaterialia} factorize the bordered equilibrium matrix once per parameter, and the gradients and the Jacobian of this work factorize the equilibrium matrix once per equilibrium.}
	\label{tab:optimizer-benchmark}
	\footnotesize
	\setlength{\tabcolsep}{4pt}
	\begin{tabular}{lrrrr}
		\hline
		Method & Evaluations & \begin{tabular}[b]{@{}r@{}}Time\\(speedup)\end{tabular} & \begin{tabular}[b]{@{}r@{}}Time per\\evaluation\end{tabular} & \begin{tabular}[b]{@{}r@{}}Mahalanobis\\distance\end{tabular} \\
		\hline
		Powell & 2908 & \SI{214}{\second} (2.9\(\times\)) & \SI{0.07}{\second} & 0.56 \\
		NOMAD & \num{12694} & \SI{1298}{\second} (0.48\(\times\)) & \SI{0.10}{\second} & 0.00 \\
		emcee & \num{864144} & \SI{5282}{\second} (0.12\(\times\)) & \SI{0.11}{\second} & 1.60 \\
		Kunselman \emph{et al.}\ (L-BFGS-B) & 229 & \SI{620}{\second} (1\(\times\)) & \SI{2.71}{\second} & 0.05 \\
		Gradients (L-BFGS-B) & 320 & \SI{35}{\second} (18\(\times\)) & \SI{0.11}{\second} & 0.03 \\
		Jacobian (least squares) & 7 & \SI{0.8}{\second} (798\(\times\)) & \SI{0.11}{\second} & 0.00 \\
		\hline
	\end{tabular}
\end{table*}

Table~\ref{tab:optimizer-convergence} compares the same methods on all the parameters and data of Cu-Mg-Ni.
Least squares converged in 8 evaluations and \SI{2.8}{\second}, and the rest of this section uses this fit.
With both gradients, L-BFGS-B ended at the same optimum after more than 800 evaluations, two orders of magnitude more than least squares, and each evaluation with the gradients of Kunselman \emph{et al.}\ took 21 times as long as with one factorization per equilibrium.
Powell's method stopped at a Mahalanobis distance of 4.3, when the relative decrease of the objective in an iteration fell below the default tolerance of SciPy, and NOMAD was still far from the optimum at the limit of 20,000 evaluations, after about \SI{5}{\hour}.
Most of the time of each evaluation of NOMAD was spent in the search of NOMAD itself, since Powell's method evaluated the same log-posterior in \SI{0.16}{\second}.
The walkers of emcee reached the mean log-posterior of the Laplace approximation after about 4000 iterations, or 1.2 million evaluations, and the best of all the samples lies in a second mode of the posterior, which is discussed below.
The parameters are strongly correlated, with condition numbers of the posterior correlation matrix of about 550 for Cu-Mg and 2900 for Cu-Mg-Ni, and scaling each parameter does not remove these correlations.
The correlations could explain why L-BFGS-B, which approximates the Hessian from a limited number of previous gradients, needed hundreds of evaluations to converge, while the Gauss-Newton approximation of the Hessian, \(\mathbf{J}^{\mathsf{T}} \mathbf{J}\), includes all the correlations at every iteration.

\begin{table*}
	\centering
	\caption{Fits of all the parameters of Cu-Mg-Ni to all the data, from the generated parameters, as in Table~\ref{tab:optimizer-benchmark}. NOMAD was stopped after 20,000 evaluations.}
	\label{tab:optimizer-convergence}
	\footnotesize
	\setlength{\tabcolsep}{4pt}
	\begin{tabular}{lrrrr}
		\hline
		Method & Evaluations & \begin{tabular}[b]{@{}r@{}}Time\\(speedup)\end{tabular} & \begin{tabular}[b]{@{}r@{}}Time per\\evaluation\end{tabular} & \begin{tabular}[b]{@{}r@{}}Mahalanobis\\distance\end{tabular} \\
		\hline
		Powell & 6087 & \SI{958}{\second} (6.6\(\times\)) & \SI{0.16}{\second} & 4.30 \\
		NOMAD & \num{20000} & \SI{17848}{\second} (0.36\(\times\)) & \SI{0.89}{\second} & 19.58 \\
		emcee & \num{2432304} & \SI{31583}{\second} (0.20\(\times\)) & \SI{0.22}{\second} & 6.13 \\
		Kunselman \emph{et al.}\ (L-BFGS-B) & 871 & \SI{6359}{\second} (1\(\times\)) & \SI{7.30}{\second} & 0.11 \\
		Gradients (L-BFGS-B) & 864 & \SI{297}{\second} (21\(\times\)) & \SI{0.34}{\second} & 0.07 \\
		Jacobian (least squares) & 8 & \SI{2.8}{\second} (2310\(\times\)) & \SI{0.34}{\second} & 0.00 \\
		\hline
	\end{tabular}
\end{table*}

\begin{figure*}
	\centering
	\includegraphics[width=\textwidth]{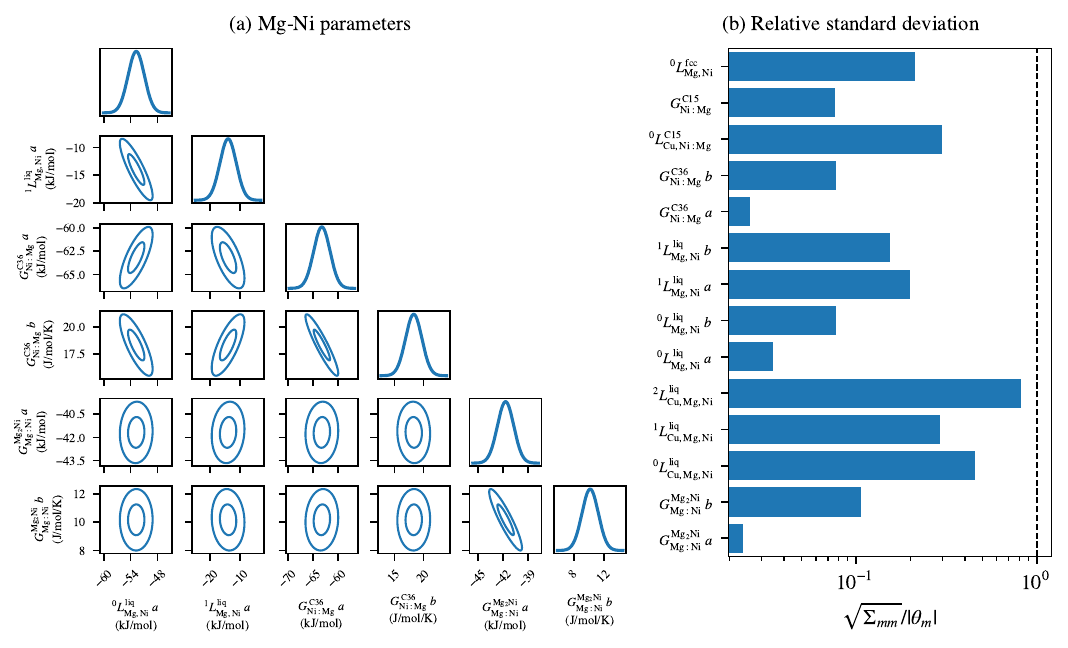}
	\caption{Laplace approximation of the posterior of selected Cu-Mg-Ni parameters at the fitted parameters. (a) Corner plot showing marginal densities and one- and two-standard-deviation ellipses. (b) Ratio of the standard deviation to the magnitude of each parameter individually. The dashed line marks a standard deviation equal to the magnitude of the parameter.}
	\label{fig:fit-and-covariance}
\end{figure*}

Figure~\ref{fig:fit-and-covariance} shows the Laplace approximation of the posterior for a subset of the binary and ternary parameters.
The corner plot in Figure~\ref{fig:fit-and-covariance}a shows the correlations between the parameters.
As expected, the constant, \(a\), and the temperature coefficient, \(b\), of each parameter of the form \(a + bT\) are anticorrelated, because the phase equilibria constrain \(a + bT\) at the temperatures of the data more tightly than either coefficient alone.
Parameters of phases in equilibrium with each other are also correlated.
For example, the constant terms of the Mg-Ni liquid and of C36 are correlated, since the liquidus of C36 constrains the Gibbs energy of C36 relative to that of the liquid.
Figure~\ref{fig:fit-and-covariance}b shows how well the data determine each parameter, as the standard deviation of the parameter relative to the magnitude of the parameter.
The energies of formation of C36 and Mg\(_2\)Ni are determined to within about 2.5\%, so the data justify these parameters.
In contrast, the standard deviation of the ternary interaction \({}^{2}L^{\text{liq}}_{\text{Cu,Mg,Ni}}\) is 80\% of the magnitude of this parameter.
Tang and Hallstedt \cite{tang2016UsingPARROTModule} suggest that a parameter with a relative standard deviation larger than about one is not well determined and should be removed or fixed, so this interaction is close to the limit for removal.

\begin{figure*}
	\centering
	\includegraphics[width=\textwidth]{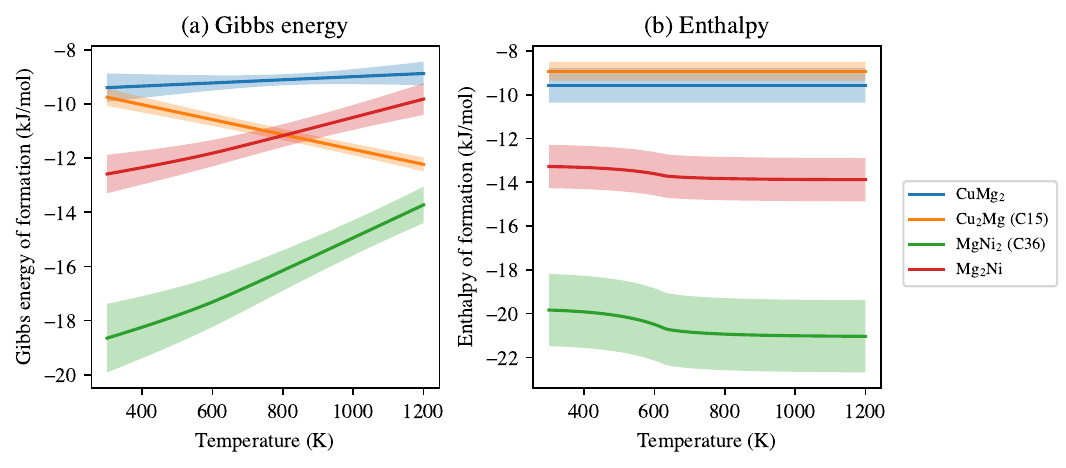}
	\caption{(a) Gibbs energy and (b) enthalpy of formation of CuMg\(_2\), Cu\(_2\)Mg (C15), MgNi\(_2\) (C36), and Mg\(_2\)Ni from 300 to \SI{1200}{\kelvin} with shaded \(3\sigma\) credible bands.}
	\label{fig:compound-formation-properties}
\end{figure*}

Figure~\ref{fig:compound-formation-properties} shows the posterior propagated to the Gibbs energies and enthalpies of formation of the four binary compounds.
These properties are linear in the parameters, so Equation~\ref{eq:propagation} is exact.
Since \(a\) and \(b\) are anticorrelated for each compound, the bands on the Gibbs energies of formation of CuMg\(_2\) and C15 are narrowest within the temperature range of the phase equilibrium data and widen toward lower and higher temperatures.
The band on the Gibbs energy of formation of C36 narrows toward high temperatures, where the liquidus of C36 and the invariants of Mg-Ni constrain the Gibbs energy of C36.

\begin{figure*}
	\centering
	\includegraphics[width=\textwidth]{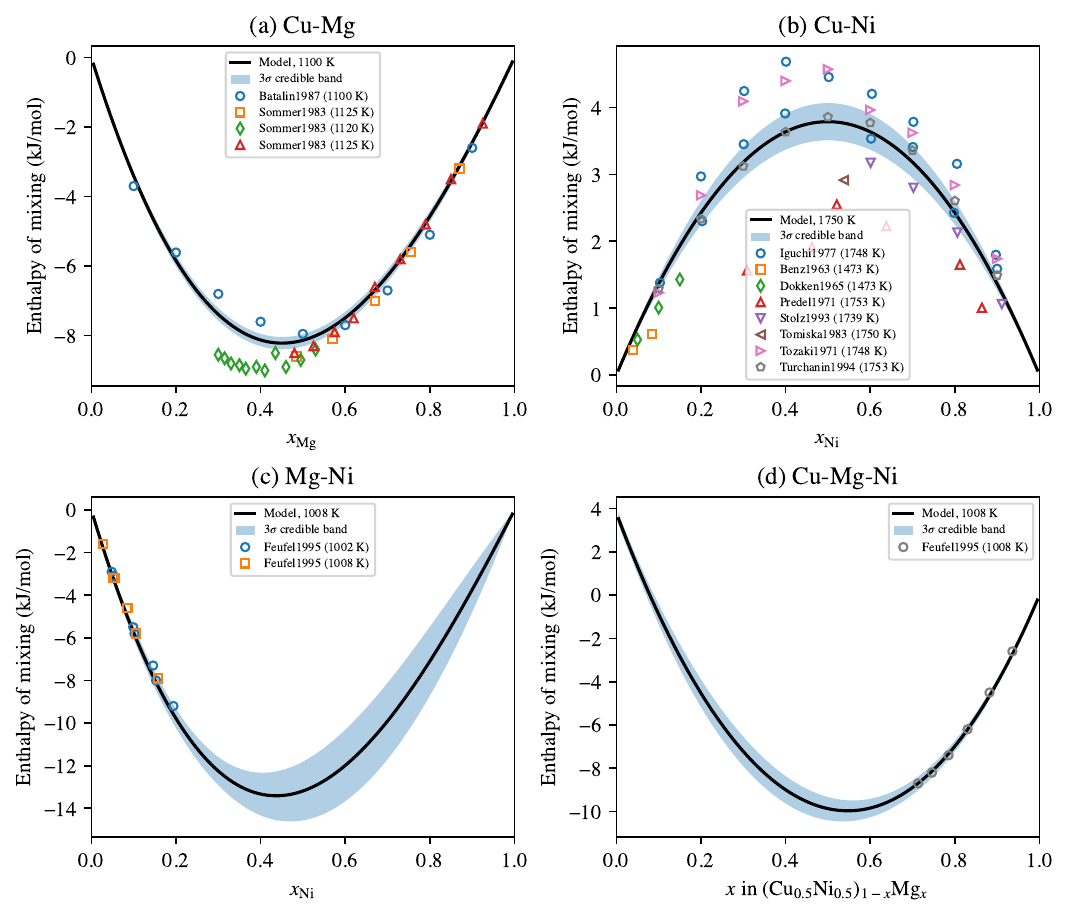}
	\caption{Enthalpy of mixing of the liquid in (a) Cu-Mg at \SI{1100}{\kelvin}, (b) Cu-Ni at \SI{1750}{\kelvin}, and (c) Mg-Ni at \SI{1008}{\kelvin} with the measured data, and (d) on the Cu\(_{0.5}\)Ni\(_{0.5}\)-Mg section of Cu-Mg-Ni at \SI{1008}{\kelvin}. Shaded bands are \(3\sigma\) credible bands.}
	\label{fig:liquid-mixing-enthalpy}
\end{figure*}

In Figure~\ref{fig:liquid-mixing-enthalpy}, the posterior is propagated to the enthalpy of mixing of the liquid.
In Cu-Mg and Cu-Ni, where the data span the whole composition range, the \(3\sigma\) bands are narrow.
In Mg-Ni, where the data of Feufel and Sommer \cite{feufel1995JournalofAlloysandCompounds} extend only to \(x_{\mathrm{Ni}} = 0.2\), the band widens toward the Ni-rich side.
On the section of Cu-Mg-Ni in Figure~\ref{fig:liquid-mixing-enthalpy}d, the band is narrow over the whole section, including compositions far from those of the enthalpies of mixing of Feufel and Sommer, because the activities of Mg in the ternary liquid of Gnanasekaran and Ipser \cite{gnanasekaran1994MetallMaterTransB} constrain the ternary parameters of the liquid.

\begin{figure*}
	\centering
	\includegraphics[width=\textwidth]{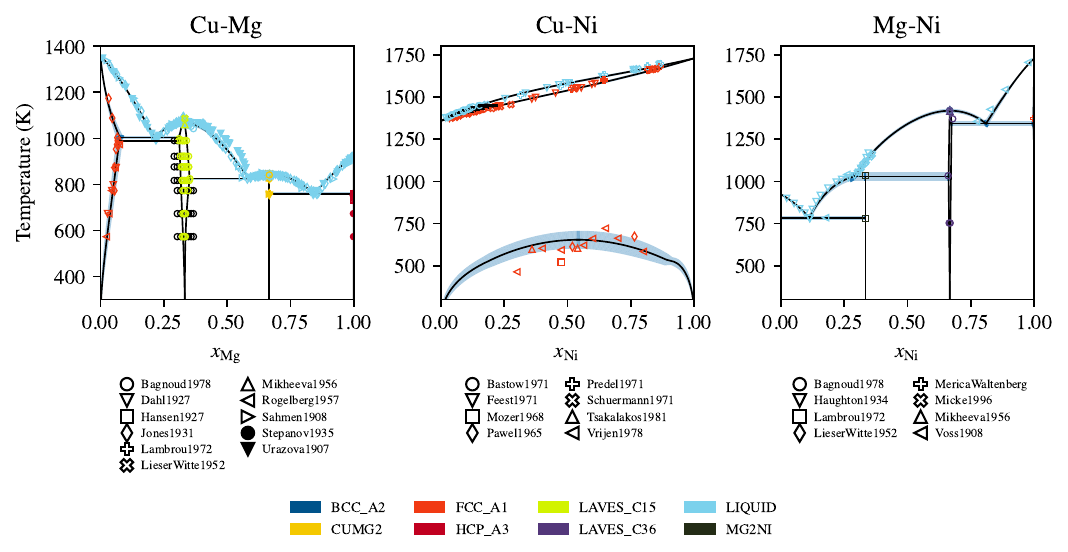}
	\caption{Calculated Cu-Mg, Cu-Ni, and Mg-Ni phase diagrams with the phase boundary data. Shaded bands are \(3\sigma\) credible bands of the displacement normal to each phase boundary and of the invariant temperatures. Ellipses are \(3\sigma\) ellipses of the phases at the invariants.}
	\label{fig:binary-phase-diagrams}
\end{figure*}

Figure~\ref{fig:binary-phase-diagrams} shows the posterior propagated to the binary phase diagrams.
The bands are narrow on the boundaries and invariants that many phase equilibrium data constrain, such as the liquidus and the invariants of Cu-Mg, and wider in Mg-Ni, on the liquidus of C36, where the data are sparse, and widest on the temperature of the peritectic of Mg\(_2\)Ni.
In Cu-Ni, the band on the top of the miscibility gap is wide, because the data on the miscibility gap carry little information in the residual of ESPEI, as discussed below.

\begin{figure}
	\centering
	\includegraphics[width=\narrowfigurewidth]{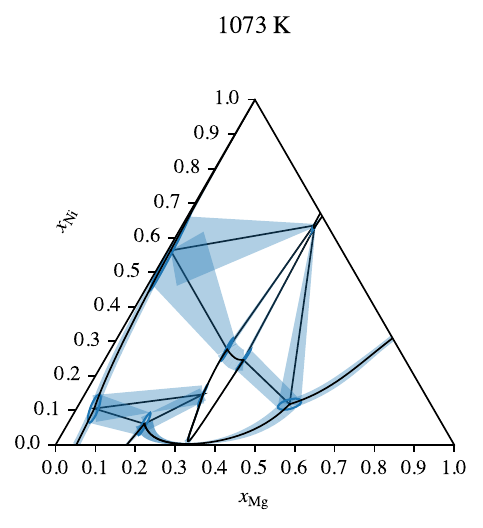}
	\caption{Isothermal section of Cu-Mg-Ni at \SI{1073}{\kelvin}. Shaded bands are \(3\sigma\) credible bands and ellipses are \(3\sigma\) ellipses of the vertices of the tie-triangles.}
	\label{fig:ternary-section}
\end{figure}

In Figure~\ref{fig:ternary-section}, the posterior is propagated to an isothermal section of Cu-Mg-Ni at \SI{1073}{\kelvin}.
The largest ellipse is that of the FCC vertex of the tie-triangle of FCC, C15, and C36, which is elongated along the Cu-Ni edge.
The Ni content of this vertex depends mostly on the Gibbs energy of MgNi\(_2\) in C36 and, through the correlations in Figure~\ref{fig:fit-and-covariance}a, on the parameters of the Mg-Ni liquid.

\begin{figure*}
	\centering
	\includegraphics[width=\textwidth]{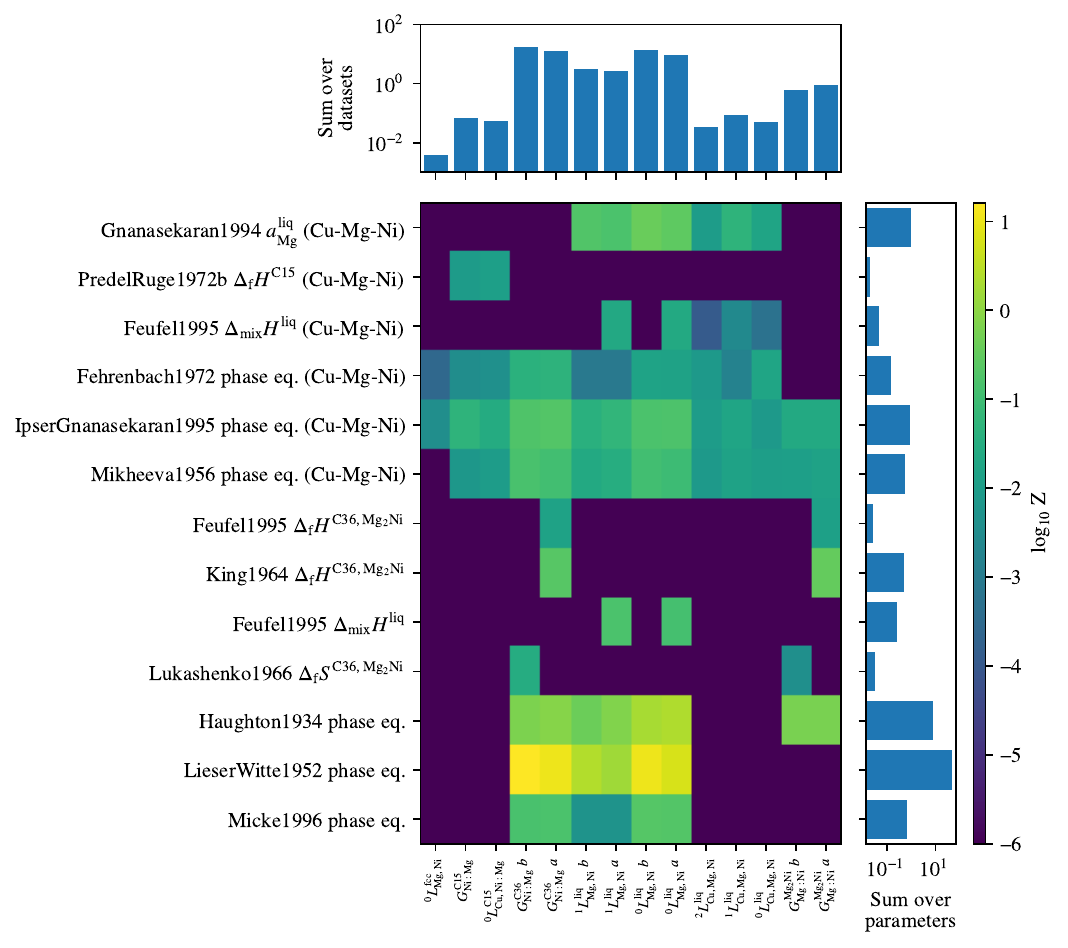}
	\caption{Scaled sensitivity of a subset of datasets (rows) to a subset of parameters (columns) per residual. The bars are the summed sensitivities of each parameter over the datasets (top) and of each dataset over the parameters (right).}
	\label{fig:scaled-sensitivity}
\end{figure*}

Figure~\ref{fig:scaled-sensitivity} shows the scaled sensitivity of a subset of the datasets to the parameters of Mg-Ni and the ternary.
The enthalpies of formation determine the constant terms of C36 and Mg\(_2\)Ni, while the phase equilibria, such as the liquidus of C36 \cite{lieser1952Z.Met.}, determine the temperature coefficients.
The phase equilibria of Haughton and Payne \cite{haughton1934J.Inst.Met.} constrain all the binary parameters of the liquid and both parameters of Mg\(_2\)Ni, since these data include the eutectic and the peritectic of Mg\(_2\)Ni.
The activities of Mg in the ternary liquid of Gnanasekaran and Ipser \cite{gnanasekaran1994MetallMaterTransB} have the largest total sensitivity of the ternary data and determine the ternary parameters of the liquid, together with the ternary phase equilibria of Fehrenbach \emph{et al.}~\cite{fehrenbach1972JMaterSci}, Ipser \emph{et al.}~\cite{ipser1995JournalofAlloysandCompounds}, and Mikheeva and Babayan \cite{mikheeva1956Dokl.Akad.NaukSSSR}.
The mixing of Cu and Ni in C15 is determined by the ternary phase equilibria, most by those of Ipser \emph{et al.}, and by the enthalpies of formation of Predel and Ruge \cite{predel1972MaterialsScienceandEngineering}, measured at nine compositions of Mg(Cu,Ni)\(_2\) with up to 40\,mol\% MgNi\(_2\).
Summed over all the residuals, the scaled sensitivity of \(\theta_m\) is \(\Sigma_{mm} (\mathbf{J}^{\mathsf{T}} \mathbf{J})_{mm}\).
For a parameter that is not correlated with the other parameters, this scaled sensitivity is the fraction of the precision of \(\theta_m\) that comes from the data rather than from the prior.
A parameter such as \({}^{0}L^{\text{BCC}}_{\text{Cu,Mg}}\) has a small scaled sensitivity and a posterior standard deviation close to the standard deviation of the prior, and is therefore determined by the prior rather than the data.

\begin{figure*}
	\centering
	\includegraphics[width=\textwidth]{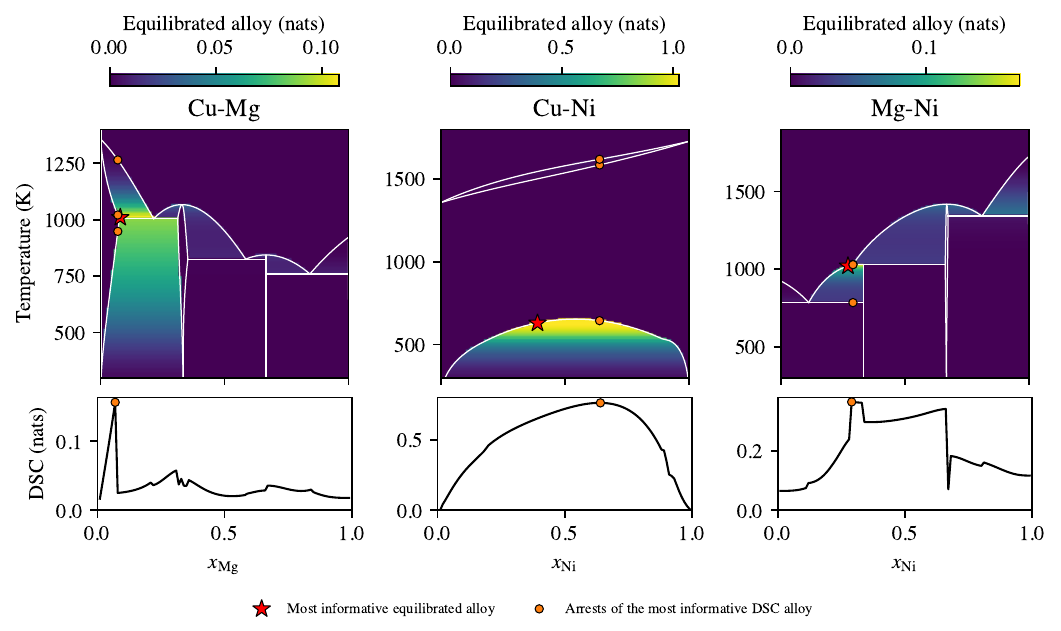}
	\caption{Expected information gain of experiments in each binary system. The top row plots the expected information gain of an equilibrated alloy at each temperature and overall composition, with the calculated phase diagram. The bottom row plots the expected information gain of DSC of an alloy as a function of the composition. The star and circle symbols indicate the most informative next experiment of each type in each system.}
	\label{fig:experimental-design}
\end{figure*}

Figure~\ref{fig:experimental-design} maps the expected information gain in the three binaries.
In the top row, an equilibrated alloy in a single-phase region has no expected gain, because the measured composition of the single phase is the composition of the alloy, which does not depend on the parameters.
A single-phase alloy also shows that no other phase forms at that composition and temperature, which PARROT uses as the condition that the driving force of a competing phase is negative \cite{tang2016UsingPARROTModule,thermo-calcsoftware2025}, but the outcome of this design includes only the measured compositions.
Within each two-phase field, the gain is constant at each temperature, since the compositions of the phases there do not depend on the composition of the alloy.
The gain is largest in the two-phase fields whose boundaries the data constrain least, such as near the top of the miscibility gap in Cu-Ni, in the field of FCC and C15 just below the eutectic of FCC and C15 in Cu-Mg, and in the field of the liquid and Mg\(_2\)Ni just below the peritectic of Mg\(_2\)Ni in Mg-Ni.
In the bottom row, DSC is most informative for alloys whose arrests are at the least certain temperatures of the calculated diagram, such as the solvus of FCC in Cu-Mg, the miscibility gap and the solidus and liquidus in Cu-Ni, and the liquidus of C36 and the peritectic of Mg\(_2\)Ni in Mg-Ni.
The gain of DSC changes abruptly where the composition of the alloy crosses the composition of a phase at an invariant, because the set of boundaries that are observed changes.
The outcomes of both designs include only the measured compositions and temperatures.
If the outcome of an experiment also included the set of phases observed, whose probabilities follow from the propagated uncertainty of the phase boundaries, a single-phase alloy close to a calculated boundary would also have a positive expected gain.
Defining such outcomes for these and other experiments is left for future work.

\begin{figure}
	\centering
	\includegraphics[width=\narrowfigurewidth]{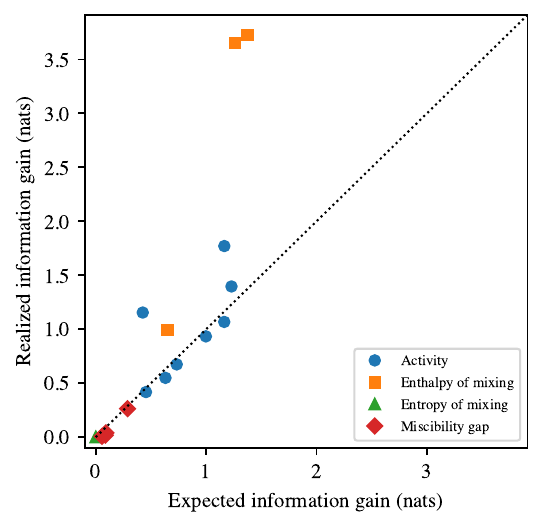}
	\caption{Realized against expected information gain of each Cu-Ni FCC dataset, from a fit without the Cu-Ni FCC datasets to a refit with one Cu-Ni FCC dataset added. The dotted line marks equal expected and realized information gain.}
	\label{fig:held-out-information}
\end{figure}

Figure~\ref{fig:held-out-information} compares the expected gain with the realized gain.
The expected gain correctly predicts that the data on the miscibility gap carry little information in the residual of ESPEI.
The realized gains of most datasets of activities lie within about one nat of the expected gains, while the realized gains of the two datasets of enthalpies of mixing with more than one measurement are more than twice the expected gains.
Since the realized gain includes half the squared Mahalanobis distance by which the MAP parameters move, a realized gain above the expected gain shows data that moved the parameters more than the posterior without these data predicted.
This result suggests that the phase equilibria of Cu-Ni leave the FCC mixing enthalpy far from the calorimetry data, outside the uncertainty of the fit without these data.

The credible bands and the expected and realized gains of Figure~\ref{fig:held-out-information} depend on the standard deviations of the residuals.
The reduced \(\chi^2\), \(\chi^2_\nu = \sum_i r_i^2 / (n - n_\theta)\), is 0.83 at the fit, but it is about 0.5 for the phase equilibrium data and between 1.5 and 1.9 for the enthalpies, entropies, and activities.
The phase equilibrium data therefore scatter less than the assigned standard deviations imply, and the other data scatter more.
A single scale on \(\boldsymbol{\Sigma}\) would barely change the credible bands and would not correct the differences between types of data or the systematic misfits of the model.
The next step toward quantitative credible bands is therefore to calibrate the standard deviations of each type of data, through the uncertainties of the data or by an automated scheme \cite{paulson2020}.
The fast fits of this work make calibration schemes that refit the parameters repeatedly more practical.

Since each step in this work takes seconds to minutes, these methods allow assessment workflows that were too slow with sampling.
For example, the parameter selection of ESPEI now fits each phase to the thermochemical data of that phase alone \cite{bocklund2024} and could instead compare candidate parameterizations by refitting all the parameters to all the data.
Agentic workflows based on large language models (LLMs) can also run staged optimizations of the parameters autonomously \cite{kushwaha2026}, where the LLM can refine the parameters iteratively from fast feedback that includes additional information such as sensitivities.
Arr\'{o}yave \cite{arroyave2026a} recently proposed recording the decisions of an assessment in a formal protocol that serves as a template for reproducible agentic assessments and re-assessments.
The optimizers in this work were run on one thread, and the residuals of different data are independent, so the evaluations could in principle be parallelized over threads to reduce the time further.

The Laplace approximation is a compact representation of the uncertainty of a database.
The TDBX format of Lin \emph{et al.}~\cite{lin2021} stores MCMC samples of the parameters in a TDB file.
For example, Lin \emph{et al.}\ stored 900 samples of 12 coefficients for Cr-Ni, or 10,800 numbers, whereas a covariance matrix of 12 parameters has 78 independent entries.
A database could instead distribute the covariance matrix, as Malakhov \cite{malakhov1997} proposed, or the Jacobian, or compute the covariance matrix from the data when needed.
Since the Laplace approximation requires only the Jacobian at the parameters of a database, the Laplace approximation can also quantify and propagate the uncertainty of existing databases without refitting the parameters.

The eigendecomposition of the Fisher information, \(\mathbf{J}^{\mathsf{T}} \mathbf{J}\), shows which combinations of parameters the data leave underdetermined, for example for the phase equilibrium data alone.
This analysis could extend the selection of parameters in ESPEI, currently limited to data of single phases \cite{bocklund2024}, to phase equilibrium data.

A limitation of the Laplace approximation and of the propagation of Equation~\ref{eq:propagation} is that both are local expansions about the MAP parameters.
Neither can capture non-local, long-tailed behavior, such as a change in the set of stable phases within the uncertainty of the parameters, and Monte Carlo methods \cite{bocklund2019,kunselman2026ActaMaterialia} will remain valuable for these cases and for checking the Laplace approximation.
The samples of emcee for Cu-Mg-Ni in Table~\ref{tab:optimizer-convergence} were used to validate the Laplace approximation after discarding the first 4000 iterations as burn-in.
Most of the samples were in the mode of the least squares optimum, where the marginal standard deviations of the parameters and the credible bands of Figures~\ref{fig:compound-formation-properties}--\ref{fig:ternary-section} computed with the covariance of the samples were within 7\% of those of the Laplace approximation.
The other samples were in a second mode with the opposite sign of \({}^{0}L^{\text{C15}}_{\text{Mg:Cu,Mg}}\).
The Laplace approximation at the least squares optimum cannot describe the second mode, and the fraction of the walkers in the second mode was still increasing at the end of the run.
Sampling the posterior with emcee took 2.4 million evaluations of the likelihood, while least squares and the Laplace approximation took 8 evaluations.

Least squares from the best sample of emcee ended at a log-posterior 9.7 higher than that of the least squares optimum, but this second mode is not physical, because C15 is stable near \(x_{\mathrm{Mg}} = 0.9\) in Cu-Mg, contrary to the phase diagram data.
The second mode has the higher posterior because the residual of a C15 vertex without a measured composition in a ternary invariant is evaluated at the most stable composition of C15, and no residual penalizes a phase that is stable where the data show other phases.
Since least squares is a local method, global optimization strategies, such as multiple starting points, basin hopping, and dual annealing, which Arr\'{o}yave \cite{arroyave2026a} used with analytical gradients, could take advantage of the speed of least squares to search for other optima.
However, as the second mode shows, a higher posterior does not imply a more physical description, so a global search also requires residuals that penalize such spurious phases.

The expected gains of Figure~\ref{fig:experimental-design} are in units of the measurements, while the phase equilibrium residual of ESPEI, which is based on driving forces, realizes this information unevenly.
With the local equilibrium hyperplane, the residual of a phase boundary point is first order in the distance between the point and the calculated phase boundary, whether the point lies inside or outside the calculated two-phase region.
However, a point on a miscibility gap that lies in the single-phase region outside the calculated gap has zero residual no matter how far the point is from the calculated gap.
The driving force per unit distance from the calculated boundary is controlled by the curvature of the Gibbs energy, which can vary strongly across a phase diagram, so a single standard deviation of the driving force weighs phase equilibrium data unevenly in units of the measurements.
The fit would be consistent with the design if each residual were scaled by the uncertainties of the measured temperature and compositions, propagated through this curvature as Lukas \emph{et al.}~\cite{lukas1977} propagated these uncertainties through the slopes of the boundaries.
A residual of the distance between the measured and calculated phase boundaries is in units of the measurements, as in the normal mode of PARROT \cite{jansson1984parrot,thermo-calcsoftware2025}, but this residual exists only where the calculated equilibrium exists.
For this reason, the alternate mode of PARROT \cite{thermo-calcsoftware2025}, the rough search of PanOptimizer \cite{cao2009}, the Calphad Optimizer of FactSage \cite{reis2025Calphad}, the algorithm of Zhang \emph{et al.}~\cite{zhang2025Calphad}, and the residual of ESPEI all compare chemical potentials or driving forces at the measured compositions.
The design should also account for outcomes that the current fit does not predict, such as a phase that is close to becoming stable.
Although this work designed equilibrated alloys and DSC experiments, the expected information gain applies to any quantity that PyCalphad computes, including thermochemical and thermophysical properties and any property of a custom PyCalphad \code{Model} object.

Since fits, uncertainties, and designs of experiments now take seconds to minutes, agentic workflows such as those of Kushwaha \emph{et al.}~\cite{kushwaha2026} and Arr\'{o}yave \cite{arroyave2026a} could soon automate almost completely the mechanical steps of a Calphad assessment.
These steps include selecting the parameters, adjusting the weights of the data, and refitting the parameters.
The work of an assessor would then consist only of the steps that control the quality of a database.
First, the existing data will still require curation and critical evaluation, although LLMs may soon accelerate this step as well.
Second, there is a need for first-principles predictions with uncertainties quantified relative to exact or experimental reference values, so that these predictions can be weighted consistently with the experimental data.
Third, there is a need for more experimental data of higher fidelity and with quantified uncertainties, which the design of experiments can direct to the most informative measurements.
Finally, there is a need for more physical model forms that can eliminate the systematic misfits of a model form that does not describe the physics of a phase correctly.

\section{Conclusions}\label{section:conclusions}

This work presented methods for Calphad assessments in ESPEI derived from the Jacobian of the residuals of all the data with respect to all the model parameters.
Since one factorization of the equilibrium matrix per equilibrium gives the analytical derivatives with respect to all the parameters, computing the Jacobian requires the same work as computing the gradient of the likelihood, and each evaluation is faster than with one factorization per parameter.
Nonlinear least squares with the Jacobian fits the parameters in orders of magnitude fewer evaluations than derivative-free optimizers and than L-BFGS-B with the gradient of the same likelihood.
Rapidly fitting all the parameters of a ternary system to all the data simultaneously on consumer hardware is now possible and enables new assessment workflows.
The same Jacobian also gives an analytical approximation of the uncertainty of the parameters and of the calculated phase diagrams and properties, the data that determine each parameter, and the expected information gain of candidate experiments.
For Cu-Mg-Ni, this approximation agreed with the samples of ensemble MCMC in the mode of the fit, and the sampling required five orders of magnitude more evaluations of the likelihood.
Since these methods are open-source in PyCalphad and ESPEI, uncertainty quantification and the design of experiments can become part of routine Calphad assessments.

\section{Acknowledgements}
Prepared by LLNL under Contract DE-AC52-07NA27344. Work at LLNL was supported by the Laboratory Directed Research and Development (LDRD) program under project tracking code 26-SI-001. The author thanks Courtney Kunselman, Richard Otis, and Nicholas Ury for discussions on this topic.

\section{Data availability}
Code and data to reproduce the figures in this paper are available on Zenodo \cite{bocklund2027jacobian-zenodo}.

\section{Declaration of generative AI and AI-assisted technologies in the manuscript preparation process}
During the preparation of this work the author used Claude Opus 5.5 to assist in drafting and editing the article.
After using this tool/service, the author reviewed and edited the content as needed and takes full responsibility for the content of the published article.

\bibliographystyle{elsarticle-num}
\bibliography{references}

\begin{thebibliography}{10}
\expandafter\ifx\csname url\endcsname\relax
  \def\url#1{\texttt{#1}}\fi
\expandafter\ifx\csname urlprefix\endcsname\relax\def\urlprefix{URL }\fi
\expandafter\ifx\csname href\endcsname\relax
  \def\href#1#2{#2} \def\path#1{#1}\fi

\bibitem{andersson2002}
J.-O. Andersson, T.~Helander, L.~H{\"o}glund, P.~Shi, B.~Sundman,
  Thermo-{{Calc}} \& {{DICTRA}}, computational tools for materials science,
  Calphad 26~(2) (2002) 273--312.
\newblock \href {https://doi.org/10.1016/S0364-5916(02)00037-8}
  {\path{doi:10.1016/S0364-5916(02)00037-8}}.

\bibitem{bale2016Calphad}
C.~Bale, E.~B{\'e}lisle, P.~Chartrand, S.~Decterov, G.~Eriksson, A.~Gheribi,
  K.~Hack, I.-H. Jung, Y.-B. Kang, J.~Melan{\c c}on, A.~Pelton, S.~Petersen,
  C.~Robelin, J.~Sangster, P.~Spencer, M.-A. Van~Ende, {{FactSage}}
  thermochemical software and databases, 2010--2016, Calphad 54 (2016) 35--53.
\newblock \href {https://doi.org/10.1016/j.calphad.2016.05.002}
  {\path{doi:10.1016/j.calphad.2016.05.002}}.

\bibitem{cao2009}
W.~Cao, S.-L. Chen, F.~Zhang, K.~Wu, Y.~Yang, Y.~Chang, R.~{Schmid-Fetzer},
  W.~Oates, {{PANDAT}} software with {{PanEngine}}, {{PanOptimizer}} and
  {{PanPrecipitation}} for multi-component phase diagram calculation and
  materials property simulation, Calphad 33~(2) (2009) 328--342.
\newblock \href {https://doi.org/10.1016/j.calphad.2008.08.004}
  {\path{doi:10.1016/j.calphad.2008.08.004}}.

\bibitem{kozeschnik2000}
E.~Kozeschnik, A numerical model for evaluation of unconstrained and
  compositionally constrained thermodynamic equilibria, Calphad 24~(3) (2000)
  245--252.
\newblock \href {https://doi.org/10.1016/S0364-5916(01)00003-7}
  {\path{doi:10.1016/S0364-5916(01)00003-7}}.

\bibitem{davies2002Calphad}
R.~H. Davies, A.~T. Dinsdale, J.~A. Gisby, J.~A.~J. Robinson, S.~M. Martin,
  {{MTDATA}} - thermodynamic and phase equilibrium software from the {{National
  Physical Laboratory}}, Calphad 26~(2) (2002) 229--271.
\newblock \href {https://doi.org/10.1016/s0364-5916(02)00036-6}
  {\path{doi:10.1016/s0364-5916(02)00036-6}}.

\bibitem{sundman2015}
B.~Sundman, X.-G. Lu, H.~Ohtani, The implementation of an algorithm to
  calculate thermodynamic equilibria for multi-component systems with non-ideal
  phases in a free software, Computational Materials Science 101 (2015)
  127--137.
\newblock \href {https://doi.org/10.1016/j.commatsci.2015.01.029}
  {\path{doi:10.1016/j.commatsci.2015.01.029}}.

\bibitem{piro2013}
M.~Piro, S.~Simunovic, T.~Besmann, B.~Lewis, W.~Thompson, The thermochemistry
  library {{Thermochimica}}, Computational Materials Science 67 (2013)
  266--272.
\newblock \href {https://doi.org/10.1016/j.commatsci.2012.09.011}
  {\path{doi:10.1016/j.commatsci.2012.09.011}}.

\bibitem{otis2017PycalphadCALPHADbasedComputational}
R.~Otis, Z.-K. Liu, {{pycalphad}}: {{CALPHAD}}-based computational
  thermodynamics in {{Python}}, Journal of Open Research Software 5 (2017) 1.
\newblock \href {https://doi.org/10.5334/jors.140}
  {\path{doi:10.5334/jors.140}}.

\bibitem{lukas2007ComputationalThermodynamicsCalphad}
H.~Lukas, S.~G. Fries, B.~Sundman, Computational {{Thermodynamics}}: {{The
  Calphad Method}}, Cambridge University Press, Cambridge, 2007.
\newblock \href {https://doi.org/10.1017/CBO9780511804137}
  {\path{doi:10.1017/CBO9780511804137}}.

\bibitem{lukas1977}
H.~Lukas, {\relax E.Th}.~Henig, B.~Zimmermann, Optimization of phase diagrams
  by a least squares method using simultaneously different types of data,
  Calphad 1~(3) (1977) 225--236.
\newblock \href {https://doi.org/10.1016/0364-5916(77)90002-5}
  {\path{doi:10.1016/0364-5916(77)90002-5}}.

\bibitem{jansson1984parrot}
B.~Jansson, Evaluation of parameters in thermochemical models using different
  types of experimental data simultaneously ({{PARROT}}), Report {{TRITA-MAC}}
  0234, Royal Institute of Technology, Materials Research Center, Stockholm,
  Sweden (Apr. 1984).

\bibitem{konigsberger1991}
E.~K{\"o}nigsberger, Improvement of excess parameters from thermodynamic and
  phase diagram data by a sequential {{Bayes}} algorithm, Calphad 15~(1) (1991)
  69--78.
\newblock \href {https://doi.org/10.1016/0364-5916(91)90027-H}
  {\path{doi:10.1016/0364-5916(91)90027-H}}.

\bibitem{konigsberger1995}
E.~K{\"o}nigsberger, G.~Eriksson, A new optimization routine for {{ChemSage}},
  Calphad 19~(2) (1995) 207--214.
\newblock \href {https://doi.org/10.1016/0364-5916(95)00021-6}
  {\path{doi:10.1016/0364-5916(95)00021-6}}.

\bibitem{reis2025Calphad}
B.~Reis, F.~Tang, P.~Keuter, M.~to~Baben, User-friendly and robust {{Calphad}}
  optimizations using {{Calphad Optimizer}} in {{FactSage}}, Calphad 88 (2025)
  102800.
\newblock \href {https://doi.org/10.1016/j.calphad.2025.102800}
  {\path{doi:10.1016/j.calphad.2025.102800}}.

\bibitem{malakhov1997}
D.~V. Malakhov, Confidence intervals of calculated phase boundaries, Calphad
  21~(3) (1997) 391--400.
\newblock \href {https://doi.org/10.1016/S0364-5916(97)00039-4}
  {\path{doi:10.1016/S0364-5916(97)00039-4}}.

\bibitem{stan2003BayesianApproachEvaluating}
M.~Stan, B.~Reardon, A {{Bayesian}} approach to evaluating the uncertainty of
  thermodynamic data and phase diagrams, Calphad 27~(3) (2003) 319--323.
\newblock \href {https://doi.org/10.1016/j.calphad.2003.11.002}
  {\path{doi:10.1016/j.calphad.2003.11.002}}.

\bibitem{honarmandi2019uq-calphad}
P.~Honarmandi, N.~H. Paulson, R.~Arr{\'o}yave, M.~Stan, Uncertainty
  quantification and propagation in {{CALPHAD}} modeling, Modelling and
  Simulation in Materials Science and Engineering 27~(3) (2019) 034003.
\newblock \href {https://doi.org/10.1088/1361-651x/ab08c3}
  {\path{doi:10.1088/1361-651x/ab08c3}}.

\bibitem{bocklund2019}
B.~Bocklund, R.~Otis, A.~Egorov, A.~Obaied, I.~Roslyakova, Z.-K. Liu, {{ESPEI}}
  for efficient thermodynamic database development, modification, and
  uncertainty quantification: Application to {{Cu}}--{{Mg}}, MRS Communications
  9~(2) (2019) 618--627.
\newblock \href {https://doi.org/10.1557/mrc.2019.59}
  {\path{doi:10.1557/mrc.2019.59}}.

\bibitem{duong2016Calphad}
T.~C. Duong, R.~E. Hackenberg, A.~Landa, P.~Honarmandi, A.~Talapatra, H.~M.
  Volz, A.~Llobet, A.~I. Smith, G.~King, S.~Bajaj, A.~Ruban, L.~Vitos, P.~E.~A.
  Turchi, R.~Arr{\'o}yave, Revisiting thermodynamics and kinetic diffusivities
  of uranium--niobium with {{Bayesian}} uncertainty analysis, Calphad 55 (2016)
  219--230.
\newblock \href {https://doi.org/10.1016/j.calphad.2016.09.006}
  {\path{doi:10.1016/j.calphad.2016.09.006}}.

\bibitem{otis2017uq}
R.~A. Otis, Z.-K. Liu, High-throughput thermodynamic modeling and uncertainty
  quantification for {{ICME}}, JOM 69~(5) (2017) 886--892.
\newblock \href {https://doi.org/10.1007/s11837-017-2318-6}
  {\path{doi:10.1007/s11837-017-2318-6}}.

\bibitem{honarmandi2019}
P.~Honarmandi, T.~Duong, S.~Ghoreishi, D.~Allaire, R.~Arroyave, Bayesian
  uncertainty quantification and information fusion in {{CALPHAD}}-based
  thermodynamic modeling, Acta Materialia 164 (2019) 636--647.
\newblock \href {https://doi.org/10.1016/j.actamat.2018.11.007}
  {\path{doi:10.1016/j.actamat.2018.11.007}}.

\bibitem{paulson2019}
N.~H. Paulson, B.~J. Bocklund, R.~A. Otis, Z.-K. Liu, M.~Stan, Quantified
  uncertainty in thermodynamic modeling for materials design, Acta Materialia
  174 (2019) 9--15.
\newblock \href {https://doi.org/10.1016/j.actamat.2019.05.017}
  {\path{doi:10.1016/j.actamat.2019.05.017}}.

\bibitem{goodman2010}
J.~Goodman, J.~Weare, Ensemble samplers with affine invariance, Communications
  in Applied Mathematics and Computational Science 5~(1) (2010) 65--80.
\newblock \href {https://doi.org/10.2140/camcos.2010.5.65}
  {\path{doi:10.2140/camcos.2010.5.65}}.

\bibitem{foreman-mackey2013}
D.~{Foreman-Mackey}, D.~W. Hogg, D.~Lang, J.~Goodman, {{emcee}}: {{The MCMC}}
  hammer, Publications of the Astronomical Society of the Pacific 125~(925)
  (2013) 306--312.
\newblock \href {http://arxiv.org/abs/1202.3665} {\path{arXiv:1202.3665}},
  \href {https://doi.org/10.1086/670067} {\path{doi:10.1086/670067}}.

\bibitem{kunselman2026ActaMaterialia}
C.~Kunselman, B.~Bocklund, R.~Otis, R.~Arr{\'o}yave, Gradient-informed
  {{Hamiltonian Monte Carlo}} for multicomponent {{CALPHAD}} model optimization
  and uncertainty quantification, Acta Materialia 315 (2026) 122412.
\newblock \href {https://doi.org/10.1016/j.actamat.2026.122412}
  {\path{doi:10.1016/j.actamat.2026.122412}}.

\bibitem{audet2026}
C.~Audet, W.~Hare, Derivative-{{Free}} and {{Blackbox Optimization}}, Springer
  {{Series}} in {{Operations Research}} and {{Financial Engineering}}, Springer
  Nature Switzerland, Cham, 2026.
\newblock \href {https://doi.org/10.1007/978-3-032-00906-7}
  {\path{doi:10.1007/978-3-032-00906-7}}.

\bibitem{kunselman2025ActaMaterialia}
C.~Kunselman, B.~Bocklund, R.~Otis, R.~Arr{\'o}yave, Analytical gradient-based
  optimization of {{CALPHAD}} model parameters, Acta Materialia 300 (2025)
  121453.
\newblock \href {https://doi.org/10.1016/j.actamat.2025.121453}
  {\path{doi:10.1016/j.actamat.2025.121453}}.

\bibitem{larsson2015Calphada}
H.~Larsson, M.~Jansson, Rate of change at equilibrium, Calphad 51 (2015)
  220--223.
\newblock \href {https://doi.org/10.1016/j.calphad.2015.10.002}
  {\path{doi:10.1016/j.calphad.2015.10.002}}.

\bibitem{kunselman2024}
C.~Kunselman, B.~Bocklund, A.~{van de Walle}, R.~Otis, R.~Arr{\'o}yave,
  Analytically differentiable metrics for phase stability, Calphad 86 (2024)
  102705.
\newblock \href {https://doi.org/10.1016/j.calphad.2024.102705}
  {\path{doi:10.1016/j.calphad.2024.102705}}.

\bibitem{otis2020}
R.~Otis, B.~Bocklund, Z.-K. Liu, Sensitivity estimation for calculated phase
  equilibria, Journal of Materials Research 36~(1) (2021) 140--150.
\newblock \href {https://doi.org/10.1557/jmr.2020.269}
  {\path{doi:10.1557/jmr.2020.269}}.

\bibitem{ury2022}
N.~Ury, R.~Otis, V.~Ravi, Generalized method of sensitivity analysis for
  uncertainty quantification in {{Calphad}} calculations, Calphad 79 (2022)
  102504.
\newblock \href {https://doi.org/10.1016/j.calphad.2022.102504}
  {\path{doi:10.1016/j.calphad.2022.102504}}.

\bibitem{guan2022ScriptaMaterialia}
P.-W. Guan, Differentiable thermodynamic modeling, Scripta Materialia 207
  (2022) 114217.
\newblock \href {https://doi.org/10.1016/j.scriptamat.2021.114217}
  {\path{doi:10.1016/j.scriptamat.2021.114217}}.

\bibitem{zhang2026}
W.~Zhang, J.-C. Crivello, Y.~Matsuoka, T.~Koyama, T.~Abe,
  Machine-learning-compatible {{CALPHAD}}-type optimization from phase
  equilibria by auto-differentiation (2026).
\newblock \href {http://arxiv.org/abs/2608.00516} {\path{arXiv:2608.00516}},
  \href {https://doi.org/10.48550/arxiv.2608.00516}
  {\path{doi:10.48550/arxiv.2608.00516}}.

\bibitem{zhang2025Calphad}
X.~Zhang, L.~Zhang, T.~Fu, J.~Wang, B.~Wang, Z.~Xie, Y.~Liu, Y.~Du, A new
  algorithm to optimize thermodynamic parameters: {{Application}} to the
  {{Ag-Pd}} and {{La-C}} systems, Calphad 89 (2025) 102810.
\newblock \href {https://doi.org/10.1016/j.calphad.2025.102810}
  {\path{doi:10.1016/j.calphad.2025.102810}}.

\bibitem{tang2016UsingPARROTModule}
F.~Tang, B.~Hallstedt, Using the {{PARROT}} module of {{Thermo-Calc}} with the
  {{Cr}}--{{Ni}} system as example, Calphad 55 (2016) 260--269.
\newblock \href {https://doi.org/10.1016/j.calphad.2016.10.003}
  {\path{doi:10.1016/j.calphad.2016.10.003}}.

\bibitem{kushwaha2026}
S.~Kushwaha, B.~Bocklund, N.~Ury, B.~Kailkhura, A.~Perron, {{LLM}} agents
  enable autonomous staged parameter optimization for {{CALPHAD}} assessment,
  submitted (2026).

\bibitem{arroyave2026a}
R.~Arr{\'o}yave, {{ORCHID-SAGE}}: {{Fully}} reproducible {{CALPHAD}} assessment
  from evidence to phase diagram (2026).
\newblock \href {http://arxiv.org/abs/2611.16308} {\path{arXiv:2611.16308}},
  \href {https://doi.org/10.48550/arxiv.2611.16308}
  {\path{doi:10.48550/arxiv.2611.16308}}.

\bibitem{hillert1981}
M.~Hillert, Some viewpoints on the use of a computer for calculating phase
  diagrams, Physica B+C 103~(1) (1981) 31--40.
\newblock \href {https://doi.org/10.1016/0378-4363(81)91000-7}
  {\path{doi:10.1016/0378-4363(81)91000-7}}.

\bibitem{jansson1984}
B.~Jansson, A general method for calculating phase equilibria under different
  conditions, Report {{TRITA-MAC}} 0233, Royal Institute of Technology,
  Materials Research Center, Stockholm, Sweden (Apr. 1984).

\bibitem{golub2013}
G.~H. Golub, C.~F. Van~Loan, Matrix {{Computations}}, 4th Edition, Johns
  Hopkins University Press, Baltimore, 2013.
\newblock \href {https://doi.org/10.56021/9781421407944}
  {\path{doi:10.56021/9781421407944}}.

\bibitem{anderson1999}
E.~Anderson, Z.~Bai, C.~Bischof, L.~S. Blackford, J.~Demmel, J.~Dongarra,
  J.~Du~Croz, A.~Greenbaum, S.~Hammarling, A.~McKenney, D.~Sorensen, {{LAPACK
  Users}}' {{Guide}}, {Society for Industrial and Applied Mathematics}, 1999.
\newblock \href {https://doi.org/10.1137/1.9780898719604}
  {\path{doi:10.1137/1.9780898719604}}.

\bibitem{powell1964TheComputerJournal}
M.~J.~D. Powell, An efficient method for finding the minimum of a function of
  several variables without calculating derivatives, The Computer Journal 7~(2)
  (1964) 155--162.
\newblock \href {https://doi.org/10.1093/comjnl/7.2.155}
  {\path{doi:10.1093/comjnl/7.2.155}}.

\bibitem{audet2022ACMTrans.Math.Softw.}
C.~Audet, S.~Le~Digabel, V.~Rochon~Montplaisir, C.~Tribes, Algorithm 1027:
  {{NOMAD}} version 4: {{Nonlinear}} optimization with the {{MADS}} algorithm,
  ACM Transactions on Mathematical Software 48~(3) (2022) 1--22.
\newblock \href {https://doi.org/10.1145/3544489} {\path{doi:10.1145/3544489}}.

\bibitem{byrd1995SIAMJ.Sci.Comput.}
R.~H. Byrd, P.~Lu, J.~Nocedal, C.~Zhu, A limited memory algorithm for bound
  constrained optimization, SIAM Journal on Scientific Computing 16~(5) (1995)
  1190--1208.
\newblock \href {https://doi.org/10.1137/0916069} {\path{doi:10.1137/0916069}}.

\bibitem{nocedal2006}
J.~Nocedal, S.~J. Wright, Numerical {{Optimization}}, Springer New York, 2006.
\newblock \href {https://doi.org/10.1007/978-0-387-40065-5}
  {\path{doi:10.1007/978-0-387-40065-5}}.

\bibitem{huijser2015}
D.~Huijser, J.~Goodman, B.~J. Brewer, Properties of the affine-invariant
  ensemble sampler's `stretch move' in high dimensions, Australian \& New
  Zealand Journal of Statistics 64~(1) (2022) 1--26.
\newblock \href {http://arxiv.org/abs/1509.02230} {\path{arXiv:1509.02230}},
  \href {https://doi.org/10.1111/anzs.12358} {\path{doi:10.1111/anzs.12358}}.

\bibitem{tierney1986JournaloftheAmericanStatisticalAssociation}
L.~Tierney, J.~B. Kadane, Accurate approximations for posterior moments and
  marginal densities, Journal of the American Statistical Association 81~(393)
  (1986) 82--86.
\newblock \href {https://doi.org/10.1080/01621459.1986.10478240}
  {\path{doi:10.1080/01621459.1986.10478240}}.

\bibitem{gueneau2022Thermo}
C.~Gu{\'e}neau, E.~Lawrence, T.~Klein, F.~Gamboa, Thermodynamic {{Modeling}} of
  the {{Uranium}}--{{Tellurium System}}: {{Estimation}} of the
  {{Uncertainties}} by a {{Bayesian Approach}}, Thermo 2~(1) (2022) 15--38.
\newblock \href {https://doi.org/10.3390/thermo2010003}
  {\path{doi:10.3390/thermo2010003}}.

\bibitem{paulson2020}
N.~H. Paulson, S.~Zomorodpoosh, I.~Roslyakova, M.~Stan, Comparison of
  statistically-based methods for automated weighting of experimental data in
  {{CALPHAD}}-type assessment, Calphad 68 (2020) 101728.
\newblock \href {https://doi.org/10.1016/j.calphad.2019.101728}
  {\path{doi:10.1016/j.calphad.2019.101728}}.

\bibitem{sundman2021Calphad}
B.~Sundman, N.~Dupin, B.~Hallstedt, Algorithms useful for calculating
  multi-component equilibria, phase diagrams and other kinds of diagrams,
  Calphad 75 (2021) 102330.
\newblock \href {https://doi.org/10.1016/j.calphad.2021.102330}
  {\path{doi:10.1016/j.calphad.2021.102330}}.

\bibitem{lindley1956Ann.Math.Statist.}
D.~V. Lindley, On a measure of the information provided by an experiment, The
  Annals of Mathematical Statistics 27~(4) (1956) 986--1005.
\newblock \href {https://doi.org/10.1214/aoms/1177728069}
  {\path{doi:10.1214/aoms/1177728069}}.

\bibitem{chaloner1995Statist.Sci.}
K.~Chaloner, I.~Verdinelli, Bayesian experimental design: {{A}} review,
  Statistical Science 10~(3) (1995) 273--304.
\newblock \href {https://doi.org/10.1214/ss/1177009939}
  {\path{doi:10.1214/ss/1177009939}}.

\bibitem{kullback1951Ann.Math.Statist.}
S.~Kullback, R.~A. Leibler, On information and sufficiency, The Annals of
  Mathematical Statistics 22~(1) (1951) 79--86.
\newblock \href {https://doi.org/10.1214/aoms/1177729694}
  {\path{doi:10.1214/aoms/1177729694}}.

\bibitem{virtanen2020NatMethods}
P.~Virtanen, R.~Gommers, T.~E. Oliphant, M.~Haberland, T.~Reddy, D.~Cournapeau,
  E.~Burovski, P.~Peterson, W.~Weckesser, J.~Bright, S.~J. {van der Walt},
  M.~Brett, J.~Wilson, K.~J. Millman, N.~Mayorov, A.~R.~J. Nelson, E.~Jones,
  R.~Kern, E.~Larson, C.~J. Carey, {\.I}.~Polat, Y.~Feng, E.~W. Moore,
  J.~VanderPlas, D.~Laxalde, J.~Perktold, R.~Cimrman, I.~Henriksen, E.~A.
  Quintero, C.~R. Harris, A.~M. Archibald, A.~H. Ribeiro, F.~Pedregosa, P.~{van
  Mulbregt}, {SciPy 1.0 Contributors}, A.~Vijaykumar, A.~P. Bardelli,
  A.~Rothberg, A.~Hilboll, A.~Kloeckner, A.~Scopatz, A.~Lee, A.~Rokem, C.~N.
  Woods, C.~Fulton, C.~Masson, C.~H{\"a}ggstr{\"o}m, C.~Fitzgerald, D.~A.
  Nicholson, D.~R. Hagen, D.~V. Pasechnik, E.~Olivetti, E.~Martin, E.~Wieser,
  F.~Silva, F.~Lenders, F.~Wilhelm, G.~Young, G.~A. Price, G.-L. Ingold, G.~E.
  Allen, G.~R. Lee, H.~Audren, I.~Probst, J.~P. Dietrich, J.~Silterra, J.~T.
  Webber, J.~Slavi{\v c}, J.~Nothman, J.~Buchner, J.~Kulick, J.~L.
  Sch{\"o}nberger, J.~V. {de Miranda Cardoso}, J.~Reimer, J.~Harrington,
  J.~L.~C. Rodr{\'i}guez, J.~{Nunez-Iglesias}, J.~Kuczynski, K.~Tritz,
  M.~Thoma, M.~Newville, M.~K{\"u}mmerer, M.~Bolingbroke, M.~Tartre, M.~Pak,
  N.~J. Smith, N.~Nowaczyk, N.~Shebanov, O.~Pavlyk, P.~A. Brodtkorb, P.~Lee,
  R.~T. McGibbon, R.~Feldbauer, S.~Lewis, S.~Tygier, S.~Sievert, S.~Vigna,
  S.~Peterson, S.~More, T.~Pudlik, T.~Oshima, T.~J. Pingel, T.~P. Robitaille,
  T.~Spura, T.~R. Jones, T.~Cera, T.~Leslie, T.~Zito, T.~Krauss, U.~Upadhyay,
  Y.~O. Halchenko, Y.~{V{\'a}zquez-Baeza}, {{SciPy}} 1.0: Fundamental
  algorithms for scientific computing in {{Python}}, Nature Methods 17~(3)
  (2020) 261--272.
\newblock \href {https://doi.org/10.1038/s41592-019-0686-2}
  {\path{doi:10.1038/s41592-019-0686-2}}.

\bibitem{gorsse2002Calphad}
S.~Gorsse, G.~J. Shiflet, A thermodynamic assessment of the {{Cu-Mg-Ni}}
  ternary system, Calphad 26~(1) (2002) 63--83.
\newblock \href {https://doi.org/10.1016/S0364-5916(02)00025-1}
  {\path{doi:10.1016/S0364-5916(02)00025-1}}.

\bibitem{xiong2008Calphad}
W.~Xiong, Y.~Du, W.-W. Zhang, W.-H. Sun, X.-G. Lu, F.-S. Pan, Thermodynamic
  reassessment of the {{Cu}}--{{Mg}}--{{Ni}} system with brief comments on the
  thermodynamic modeling of the sub-systems, Calphad 32~(4) (2008) 675--685.
\newblock \href {https://doi.org/10.1016/j.calphad.2008.09.010}
  {\path{doi:10.1016/j.calphad.2008.09.010}}.

\bibitem{bocklund2024}
B.~Bocklund, A.~Perron, J.~T. McKeown, K.~M. Bertsch, Implementation of an
  extensible property modeling framework in {{ESPEI}} with applications to
  molar volume and elastic stiffness models, Calphad 86 (2024) 102720.
\newblock \href {https://doi.org/10.1016/j.calphad.2024.102720}
  {\path{doi:10.1016/j.calphad.2024.102720}}.

\bibitem{branch1999SIAMJ.Sci.Comput.}
M.~A. Branch, T.~F. Coleman, Y.~Li, A subspace, interior, and conjugate
  gradient method for large-scale bound-constrained minimization problems, SIAM
  Journal on Scientific Computing 21~(1) (1999) 1--23.
\newblock \href {https://doi.org/10.1137/s1064827595289108}
  {\path{doi:10.1137/s1064827595289108}}.

\bibitem{zhao2007}
J.-C. Zhao, Methods for {{Phase Diagram Determination}}, Elsevier, 2007.
\newblock \href {https://doi.org/10.1016/B978-0-08-044629-5.X5000-9}
  {\path{doi:10.1016/B978-0-08-044629-5.X5000-9}}.

\bibitem{feufel1995JournalofAlloysandCompounds}
H.~Feufel, F.~Sommer, Thermodynamic investigations of binary liquid and solid
  {{Cu-Mg}} and {{Mg-Ni}} alloys and ternary liquid {{Cu-Mg-Ni}} alloys,
  Journal of Alloys and Compounds 224~(1) (1995) 42--54.
\newblock \href {https://doi.org/10.1016/0925-8388(95)01526-4}
  {\path{doi:10.1016/0925-8388(95)01526-4}}.

\bibitem{gnanasekaran1994MetallMaterTransB}
T.~Gnanasekaran, H.~Ipser, Thermodynamic properties of ternary liquid
  {{Cu-Mg-Ni}} alloys, Metallurgical and Materials Transactions B 25~(1) (1994)
  63--72.
\newblock \href {https://doi.org/10.1007/bf02663179}
  {\path{doi:10.1007/bf02663179}}.

\bibitem{lieser1952Z.Met.}
K.~H. Lieser, H.~Witte, Untersuchungen in den tern\"aren {{Systemen
  Magnesium-Kupfer-Zink}}, {{Magnesium-Nickel-Zink}} und
  {{Magnesium-Kupfer-Nickel}}, Zeitschrift f\"ur Metallkunde 43~(11) (1952)
  396--401.
\newblock \href {https://doi.org/10.1515/ijmr-1952-431103}
  {\path{doi:10.1515/ijmr-1952-431103}}.

\bibitem{haughton1934J.Inst.Met.}
J.~L. Haughton, R.~J.~M. Payne, Alloys of magnesium research. {{Part I}}.
  {{The}} constitution of the magnesium and nickel, Journal of the Institute of
  Metals 54 (1934) 275--283.

\bibitem{fehrenbach1972JMaterSci}
P.~J. Fehrenbach, H.~W. Kerr, P.~Niessen, The constitution of {{Cu-Ni-Mg}}
  alloys, Journal of Materials Science 7~(10) (1972) 1168--1174.
\newblock \href {https://doi.org/10.1007/bf00550200}
  {\path{doi:10.1007/bf00550200}}.

\bibitem{ipser1995JournalofAlloysandCompounds}
H.~Ipser, T.~Gnanasekaran, S.~Boser, H.~Mikler, A contribution to the ternary
  copper-magnesium-nickel phase diagram, Journal of Alloys and Compounds
  227~(2) (1995) 186--192.
\newblock \href {https://doi.org/10.1016/0925-8388(95)01633-3}
  {\path{doi:10.1016/0925-8388(95)01633-3}}.

\bibitem{mikheeva1956Dokl.Akad.NaukSSSR}
V.~I. Mikheeva, G.~G. Babayan, Doklady Akademii Nauk SSSR 108 (1956)
  1086--1087.

\bibitem{predel1972MaterialsScienceandEngineering}
B.~Predel, H.~Ruge, {Beitrag zur Frage nach den Bindungsverh\"altnissen in
  Laves-Phasen}, Materials Science and Engineering 9 (1972) 333--338.
\newblock \href {https://doi.org/10.1016/0025-5416(72)90051-1}
  {\path{doi:10.1016/0025-5416(72)90051-1}}.

\bibitem{thermo-calcsoftware2025}
{Thermo-Calc Software}, Data optimization ({{PARROT}}), \textbraceleft
  Thermo-Calc\textbraceright{} 2025b documentation, General Reference (2025).

\bibitem{lin2021}
Y.~Lin, A.~Saboo, R.~Frey, S.~Sorkin, J.~Gong, G.~B. Olson, M.~Li, C.~Niu,
  {{CALPHAD}} uncertainty quantification and {{TDBX}}, JOM 73~(1) (2021)
  116--125.
\newblock \href {https://doi.org/10.1007/s11837-020-04405-z}
  {\path{doi:10.1007/s11837-020-04405-z}}.

\bibitem{bocklund2027jacobian-zenodo}
B.~Bocklund, Data for ``{{Calphad}} model optimization, uncertainty
  quantification, and experimental design from analytical {{Jansson}}
  derivatives'' (2027).
\newblock \href {https://doi.org/10.5281/zenodo.25815253}
  {\path{doi:10.5281/zenodo.25815253}}.

\end{thebibliography}

\appendix
\section{List of Symbols}

\setglossarypreamble[symbols]{
    \textit{Bold lowercase symbols (e.g.\ \(\mathbf{r}\)) denote vectors and bold uppercase symbols (e.g.\ \(\mathbf{J}\)) denote matrices.}
}
\printunsrtglossary[
	type=symbols,
	title={},
	]

\end{document}